# Differential Seismogenic Models of Moderate-to-Strong Earthquakes in the Southwestern South China Block: Evidence from Deep Electrical Structure Imaging of Three Typical Earthquakes in Guangxi

Xiaoyu Lou[1#], Sha Li[2,3#], Yan Zhan[1*], Bin Zhou[4*], Jiawei Li[5], Xuehua Liu[1,6], Lei Li[2,3], Chunheng Yan[2,3], Shan Su[2,3], Jingzhong Zeng[2,3]

[1] *State Key Laboratory of Earthquake Dynamics and Forecasting, Institute of Geology, China Earthquake Administration, Beijing 100029, China*

[2] *Earthquake Agency of Guangxi Zhuang Autonomous Region, Nanning 530022, China*

[3] *Beihai Weizhou Island Marine Geophysics Observation and Research Station of Guangxi, Nanning 530022, China*

[4] *Sichuan Earthquake Agency, Chengdu 610041, China*

[5] *Institute of Risk Analysis, Prediction and Management (Risks-X), Academy for Advanced Interdisciplinary Studies, Southern University of Science and Technology (SUSTech), Shenzhen 518055, China*

[6] *Geophysical Exploration Center, China Earthquake Administration, Zhengzhou 450002, China*

# These authors contributed equally to this work

*Corresponding authors: E-mail: zhanyan@ies.ac.cn, dztzb@163.com

**Abstract** On 18 May 2026, two M5.2 earthquakes struck Liuzhou, Guangxi, China, causing casualties and secondary geological hazards, including ground collapse and rockfalls, despite their moderate magnitudes. Liuzhou is situated in an intracontinental karst region of South China, where historical moderate-to-strong earthquakes are rare, no obvious active faults have been identified at the surface, and seismogenic structures remain poorly understood. We performed three-dimensional resistivity inversion using pre-earthquake broadband magnetotelluric data from 32 stations and integrated the results with relocated hypocenters, focal mechanisms, and hydrogeological observations to investigate the seismogenic environment. The results reveal pronounced electrical heterogeneity in the upper crust, with the mainshocks and clustered aftershocks concentrated along shallow transition zones between resistive and conductive bodies, which may favor stress concentration and rupture nucleation. Combined with thrust focal mechanisms and fault geometry, these observations suggest that the Futang fault and adjacent concealed fracture zones constitute the primary seismogenic structures. The temporal evolution of the swarm broadly corresponds to two episodes of heavy rainfall and fluctuations in the Liujiang River water level. The conductive damage zone associated with the Futang fault may provide preferential pathways for fluid migration. Hydraulic diffusivity estimates and ETAS modeling suggest the potential involvement of pore pressure perturbations in swarm evolution. Under the regional tectonic stress regime, rainfall-driven fluid infiltration through karst systems and fault damage zones may increase pore pressure and reduce effective normal stress, thereby facilitating the triggering of shallow seismicity. Compared with the 1936 Lingshan M6¾ and 2019 Beiliu M5.2 earthquakes, the Liuzhou earthquakes occurred at shallower depths and were concentrated along shallow resistivity transition zones, highlighting differences in intraplate seismogenic mechanisms across the southwestern South China Block. These findings provide subsurface electrical constraints on the genesis of moderate-to-strong earthquakes in regions of low seismicity and contribute to seismic hazard assessment in karst regions.

# 1 Introduction

According to the China Earthquake Networks Center (CENC), two $M5.2$ earthquakes struck Liunan District, Liuzhou City, Guangxi, at 00:21 and 21:44 on 18 May 2026 (Figure 1). The two mainshocks occurred in close proximity and had focal depths of only about 4 km. Together, they constituted the most significant instrumentally recorded shallow moderate-magnitude earthquake swarm in the Liuzhou region. By 9 June 2026, 2475 aftershocks with $ML \geqslant 0$ had been recorded in the epicentral area, including three events with $ML \geqslant 4.0$. The largest aftershock had a magnitude of $M_L 4.2$. The swarm caused two fatalities and seven injuries, destroyed 15 houses, severely damaged additional buildings, and triggered secondary geological hazards, including ground collapse and rockfalls. This represents a rare case in which moderate-magnitude earthquakes produced disproportionately severe damage. In South China, moderate-to-strong earthquakes are concentrated mainly along the coastal region, whereas Liuzhou lies within the continental interior. This inland region is characterized by relatively weak neotectonic activity and a sparse historical record of moderate-to-strong earthquakes. In addition, no active surface fault has been identified that clearly corresponds to the 2026 earthquake swarm. These features make it important to investigate the seismogenic structure and deep seismogenic environment of the Liuzhou earthquake swarm. Clarifying which tectonic structures control its occurrence and characterizing deep source-region conditions are important for improving understanding of moderate-to-strong earthquake hazards in South China. Such investigations can also provide a scientific basis for earthquake-resistant design and disaster mitigation.

Previous studies have shown that moderate-to-strong earthquakes are influenced by the regional tectonic stress field and the geometry of active faults. Their occurrence is also closely associated with fluid pressure in fault zones, source-region heterogeneity, and coupling between shallow and deep crustal structures (Sibson, 1992; Ogawa et al., 2001; Becken et al., 2011). Magnetotelluric (MT) sounding is highly sensitive to conductivity contrasts produced by interconnected fluids, fluid-filled fractures, fault damage zones, and lithological boundaries. Recent advances in three-dimensional and probabilistic inversion have markedly improved the ability of MT methods to resolve complex electrical structures. These developments have also increased the reliability of the resulting resistivity models (Peng et al., 2024). Accordingly, MT imaging can delineate concealed faults, fluid-migration pathways, and resistivity transition zones. Such information provides important constraints on source-region structure and supports the interpretation of earthquake activity (Unsworth and Bedrosian, 2004; Becken and Ritter, 2012; Kaya et al., 2013). Over the past decade, MT studies have been widely conducted in major earthquake regions along the eastern margin of the Tibetan Plateau. These include the Wenchuan,

Lushan, Ludian, and Jiuzhaigou earthquake areas. Collectively, these studies show that mainshock and aftershock distributions are closely related to subsurface resistivity structures (Zhao et al., 2012; Zhan et al., 2013; Wang et al., 2014; Zhan et al., 2021; Zhao et al., 2022; Ye et al., 2021; Cai et al., 2023; Sun et al., 2020; Yu et al., 2022; Zhou et al., 2026). MT observations have also been applied to the 1936 Lingshan *M*6 ¾ earthquake in Guangxi, the largest historical onshore earthquake recorded in South China (Figure 1a, LSEQ). The results identified the NE-trending Fangcheng-Lingshan fault as the seismogenic fault and placed the hypocenter within a rigid resistive body. Electrically, this body was characterized by a resistive domain flanked by two conductive zones. Under the coupled influence of tectonic stress and deep thermal dynamics, rupture occurred along a mechanically weak fault embedded within the resistive body. This process was interpreted to have ultimately triggered the Lingshan earthquake (Zhou et al., 2024; Yan et al., 2023). For the 2019 Beiliu *M*5.2 earthquake in Guangxi (Figure 1a, BLEQ), MT imaging revealed a mushroom-shaped resistive body associated with the Yunkai magmatic arc. The earthquake occurred within this resistive body. Its occurrence was interpreted to have been controlled by oblique upwelling of hot mantle material. Deformation was further considered to be modulated by a ductile shear zone along the boundary of the resistive body (Yan et al., 2023).

Broadband magnetotelluric (MT) data were acquired at 32 sites around the Liuzhou earthquake swarm between January and March 2025 (Figure 1). We applied three-dimensional inversion to these data to image the deep electrical structure beneath the study area. The resulting MT model was then integrated with relocated earthquake hypocenters, focal mechanism solutions, regional fault structures, and hydrogeological data. This integrated analysis was used to investigate the pre-existing seismogenic structures and deep seismogenic environment of the Liuzhou earthquake swarm. Furthermore, the potential relationships among heavy rainfall, pore pressure diffusion, and the triggering of the Liuzhou earthquake swarm were explored. We also compared the Liuzhou results with those for the 1936 Lingshan *M*6¾ and 2019 Beiliu *M*5.2 earthquakes. Both earthquakes occurred within the coastal seismic belt of South China. Through this comparison, we explore differences in the seismogenic environments of moderate-to-strong earthquakes across different tectonic settings in the southwestern South China Block.

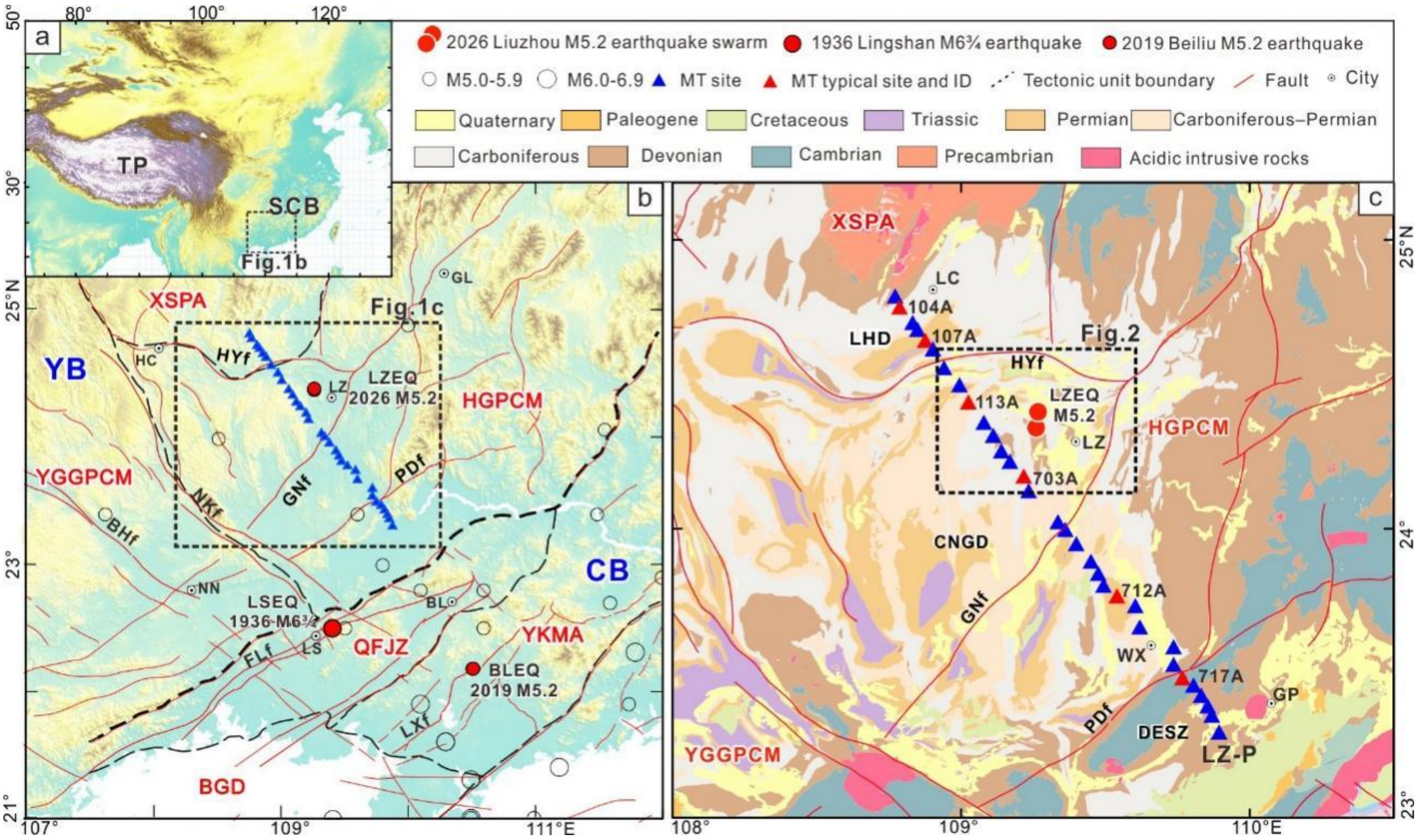

Figure 1. Fault systems in the southwestern South China Block, regional geological setting of the Liuzhou earthquake swarm, and distribution of magnetotelluric (MT) sites.

(a) Simplified tectonic map of China and adjacent regions. TP, Tibetan Plateau; SCB, South China Block. (b) Topography and major fault systems in the southwestern South China Block. YB, Yangtze Block; CB, Cathaysia Block; YGGPCM, Yunnan – Guizhou – Guangxi Passive Continental Margin; HGPCM, Hunan – Guangxi Passive Continental Margin; XSPA, Xuefeng – Sibao Paleo-Island Arc; QFJZ, Qinzhou – Fangcheng Junction Zone; YKMA, Yunkai Magmatic Arc; BGD, Beibu Gulf Depression; HYf, Hechi – Yizhou fault; GNf, Guilin – Nanning fault; PDf, Pingxiang – Dali fault; FLf, Fangcheng – Lingshan fault; LXf, Lianjiang – Xinyi fault; NKf, Nandan – Kunlunguan fault; BHf, Baise – Hepu fault. HC, Hechi; GL, Guilin; NN, Nanning; LZ, Liuzhou; BL, Beiliu; LS, Lingshan. (c) Regional geological setting of the Liuzhou earthquake swarm and distribution of MT sites. CNGD, Central Guangxi – Northeastern Guangxi Depression; DESZ, Dayaoshan Marginal Subsidence Zone. LC, Luocheng; WX, Wuxuan; GP, Guiping; LZEQ, Liuzhou earthquake; LSEQ, Lingshan earthquake; BLEQ, Beiliu earthquake.

## 2. Regional Geological Setting and Earthquake Relocation of the Liuzhou Earthquake Swarm

The Liuzhou earthquake swarm occurred in the southwestern South China Block (SCB). The SCB comprises the Yangtze Block (YB) and Cathaysian Block (CB), separated by the Qinzhou Bay-Hangzhou Bay Tectonic Junction Zone (QHTJZ). The QHTJZ extends northeastward to Hangzhou Bay in Zhejiang Province and southwestward to Qinzhou Bay in Guangxi (Figure 1a) (Shui et al., 1986; Gilder et al., 1996; Yang and Mei, 1997; Xia et al., 2018). Within the southwestern SCB (Figure 1b), the Yangtze and Cathaysian blocks show markedly different tectonic characteristics. The Yangtze Block consists of a pre-Nanhua basement covered by sedimentary sequences deposited since the Nanhua Period. The western Yangtze region, centered on the Sichuan Basin, has remained a relatively stable cratonic domain since the Nanhua Period. By contrast, the southwestern Yangtze Block underwent repeated Paleozoic-Mesozoic orogenic reactivation during cratonization and is therefore regarded as a disrupted quasi-cratonic unit (Zhang et al., 2013). This block is further divided into the Yunnan–Guizhou–Guangxi Passive Continental Margin (YGGPCM), Hunan–Guangxi Passive Continental Margin (HGPCM), and Xuefeng–Sibao Paleo-island Arc (XSPA) (Guangxi Zhuang Autonomous Region Institute of Regional Geological Survey, 2016). In contrast, the Cathaysian Block is a Phanerozoic orogenic domain that experienced extensive metamorphism, magmatism, and structural reworking (Zhang et al., 2013). It mainly comprises the Qinzhou–Fangcheng Junction Zone (QFJZ), Yunkai Magmatic Arc (YKMA), and Beibu Gulf Depression (BGD) (Guangxi Zhuang Autonomous Region Institute of Regional Geological Survey, 2016).Three major fault sets, trending NE, NW, and approximately E–W, are developed in the area shown in Figure 1b. The NE-trending fault systems are large in scale and record prolonged tectonic activity. From northwest to southeast, they mainly include the Guilin–Nanning fault (GNf), Pingxiang–Dali fault (PDf), Fangcheng–Lingshan fault (FLf), and Lianjiang–Xinyi fault (LXf). NW-trending faults are continuously exposed in the northwestern part of the region but become discontinuous toward the southeast. These faults formed mainly during disintegration of the Late Paleozoic carbonate platform and include the Nandan–Kunlunguan fault (NKf) and Baise–Hepu fault (BHf). The main approximately E–W-trending structure is the Hechi–Yizhou fault (HYf) (Wu, 1980; Zhang, 1999; Liang and Li, 2005; Zhou et al., 2024). The Liuzhou earthquake swarm occurred near the intersection of the regional GNf and HYf fault zones.

At a finer tectonic scale, the Pingxiang-Dali fault divides the Hunan-Guangxi Passive Continental Margin into two secondary units. These two units are the Central-Northeastern Guangxi Depression (CNGD) to the northwest and the Dayaoshan Epicontinental Subsidence Zone (DESZ) to the southeast (Guangxi Zhuang Autonomous Region Institute of Regional Geological Survey, 2016) (Figure 1c). The Liuzhou earthquake swarm occurred within the CNGD, which has undergone multiple episodes of extension, compression, and fault-block deformation. Thick Devonian to Middle-Lower Triassic carbonate, siliceous, and clastic sedimentary sequences are widely exposed at the surface. Neotectonic activity has been relatively weak in this region. Nevertheless, prolonged dissolution of widespread carbonate rocks under a warm and humid climate has generated typical karst landforms. These include peak-cluster terrain, solution depressions, underground caves, and isolated-peak plains.

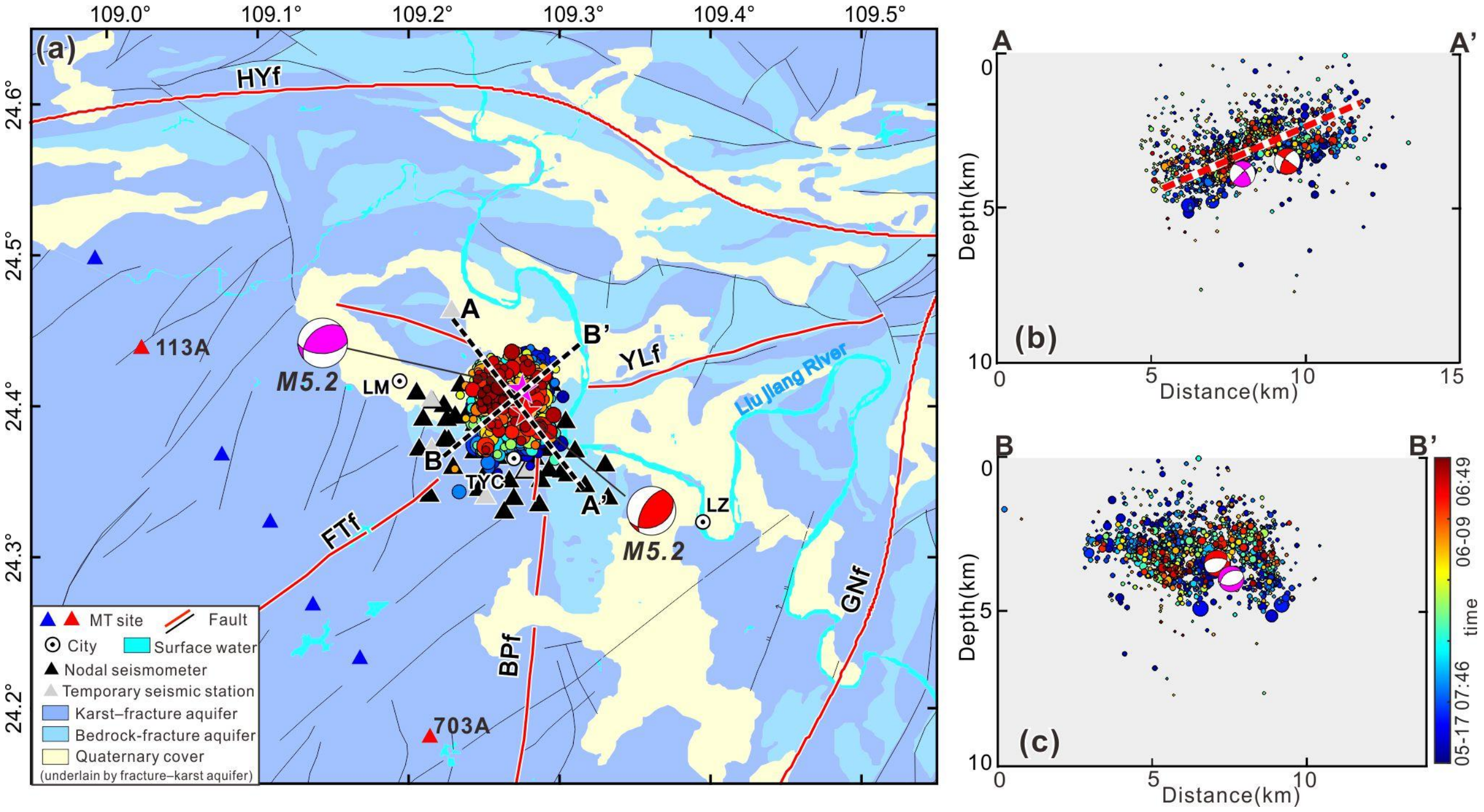

Figure 2. Fault distribution, hydrogeological conditions, and precise relocation of the aftershock swarm near the 2026 Liuzhou earthquake swarm. (a) Spatial distribution of faults, hydrogeological units, earthquake epicenters, MT sites, and seismic stations; (b) hypocentral distribution along profile A–A′; (c) hypocentral distribution along profile B–B′. The colors of the earthquake symbols indicate their occurrence times.

HYf, Hechi-Yizhou fault; GNf, Guilin-Nanning fault; FTf, Futang fault; BPf, Baipeng fault; YLf, Yangliu fault; LZ, Liuzhou; LM, Luoman; TYC, Taiyangcun.

The magnetotelluric profile used in this study extends northwest-southeast across the Luocheng-Huanjiang Depression (LHD), CNGD, and DESZ (Figure 1c). The LHD is a secondary tectonic unit of the Xuefeng – Sibao Paleo-island Arc (XSPA). The CNGD and DESZ belong to the Hunan-Guangxi Passive Continental Margin (HGPCM). The area affected by the Liuzhou earthquake swarm is characterized mainly by erosional-dissolution peak-forest and valley karst topography. Devonian-Carboniferous limestone and dolomite, together with Quaternary alluvial deposits, are exposed at the surface. In bedrock areas, groundwater occurs mainly as bedrock-fracture water and karst fracture-cavity water. Beneath the Quaternary cover, groundwater occurs mainly in fracture-cavity systems (Figure 2). Groundwater in the epicentral area is recharged primarily by precipitation and lateral subsurface inflow. The runoff and discharge patterns of karst groundwater are strongly controlled by both the degree and geometry of karst development.

Several faults occur near the earthquake swarm, including the NE-trending Yangliu fault (YLf), approximately N-S-trending Baipeng fault (BPf), and NE-trending Futang fault (FTf). No clear evidence indicates significant activity along these faults since the Late Pleistocene (Guangxi Zhuang Autonomous Region Risk Prevention and Control Center, 2014) (Figure 2).

# 3. Magnetotelluric Data Acquisition, Processing, and Electrical Characteristics

## 3.1. Magnetotelluric Data Acquisition and Processing

In 2025, the LZ-P magnetotelluric profile was deployed near the Liuzhou earthquake swarm, with its location shown in Figure 1c. The approximately 210-km-long profile trends NW-SE, extending from Luocheng through Liuzhou and Wuxuan to the vicinity of Guiping. Along its course, LZ-P crosses the Luocheng–Huanjiang Depression (LHD), Central–Northeastern Guangxi Depression (CNGD), and Dayaoshan Epicontinental Subsidence Zone (DESZ). It also intersects three regional fault zones: the Hechi–Yizhou Fault (HYf), Guilin–Nanning fault (GNf), and Pingxiang–Dali fault (PDf). Near the epicentral area, the profile additionally crosses the Futang fault (FTf) and Baipeng fault (BPf), two secondary faults (Figures 1c and 2). Field measurements were made using MTU-5A electromagnetic systems manufactured by Phoenix Geophysics, Canada. At each site, five electromagnetic components were recorded. These comprised two orthogonal horizontal electric-field components, two orthogonal horizontal magnetic-field components, and one vertical magnetic-field component. The horizontal components were oriented north-south and east-west. The profile passes through densely populated areas where anthropogenic electromagnetic noise is relatively strong. To improve data quality, remote-reference and non-robust processing techniques were therefore applied (Gamble et al., 1979; Egbert and Booker, 1986; Han et al., 2022). Following processing and quality assessment, high-quality MT responses were obtained at 32 sites. The 2026 Liuzhou earthquake swarm was located approximately 15 km northeast of the LZ-P profile.

## 3.2 MT Data Characteristics and Analysis

Representative apparent resistivity and phase curves from selected sites along profile LZ-P are shown in Figure 3a. Figure 3b shows the corresponding frequency-dependent distribution of the phase tensor rotational invariant $\varphi_2$, which provides an indication of how apparent resistivity varies with frequency. In general, $\varphi_2 > 45°$ corresponds to decreasing apparent resistivity with decreasing frequency, whereas $\varphi_2 < 45°$ indicates increasing apparent resistivity toward lower frequencies (Heise et al., 2008). Both the MT response curves and $\varphi_2$ vary distinctly among the tectonic units. In the Luocheng–Huanjiang Depression (LHD), GXHC104A and GXHC107A show apparent resistivities of several hundred to several thousand $\Omega \cdot m$ at high frequencies. Toward lower frequencies, these values decrease to several tens of $\Omega \cdot m$. Consistent with this trend, $\varphi_2$ is relatively low at short periods and rises to moderately high or high values at intermediate to long periods. This response is indicative of a resistive shallow section overlying a pronounced conductive structure at depth. Within the Central–Northeastern Guangxi Depression (CNGD), apparent resistivity at GXHC113A and GXYL703A generally decreases from high to low frequencies. Their $\varphi_2$ values are relatively high at short periods but decline to low or moderately low values at intermediate and long periods. Together, these responses suggest pronounced electrical heterogeneity and the development of conductive structures at depth beneath the CNGD. At GXYL712A, near the southeastern margin of the CNGD, apparent resistivity follows a relatively low–high–low pattern as frequency decreases. Most short-period $\varphi_2$ values are below 45°, while higher values prevail at intermediate to long periods. This pattern indicates a shallow resistive structure overlying a deeper conductive zone. At GXYL717A in the Damingshan Uplift (DMSU), apparent resistivity remains relatively high at short to intermediate periods before decreasing markedly at long periods. High to moderately high $\varphi_2$ values also occur over the short- to intermediate-period range. These characteristics imply a conductive structure within the middle to upper crust beneath the DESZ. Sites near the Hechi–Yizhou fault (HYf), Guilin–Nanning fault (GNf), and Pingxiang–Dali fault (PDf) show another distinctive pattern. They exhibit relatively high $\varphi_2$ values at intermediate to high frequencies, together with pronounced phase contrasts across the fault zones. Pronounced contrasts in the phase tensor invariants are also observed across the Futang fault (FTf). These observations suggest that both the major regional faults and the FTf coincide with distinct boundaries in the subsurface electrical structure.

The magnitude of the phase-tensor skew angle, $|\beta|$, provides an indicator of the dimensionality of subsurface electrical structures (Caldwell et al., 2004; Bibby et al., 2005). Given the ambient noise level and data uncertainties in the study area, $|\beta|>5°$ is taken to indicate pronounced three-dimensionality (Booker, 2014; Cai et al., 2017). The distribution of $|\beta|$ along profile LZ-P is shown in Figure 3c. At short periods, relatively small $|\beta|$ values occur at some sites, suggesting that the shallow electrical structure can locally be approximated as one- or two-dimensional. However, $|\beta|$ generally increases with increasing period. At intermediate to long periods, $|\beta|$ values exceed 5° at most sites and frequently approach or exceed 10°. The widespread occurrence of large $|\beta|$ values along the profile indicates pronounced three-dimensionality of the subsurface electrical structure, particularly at greater depths.

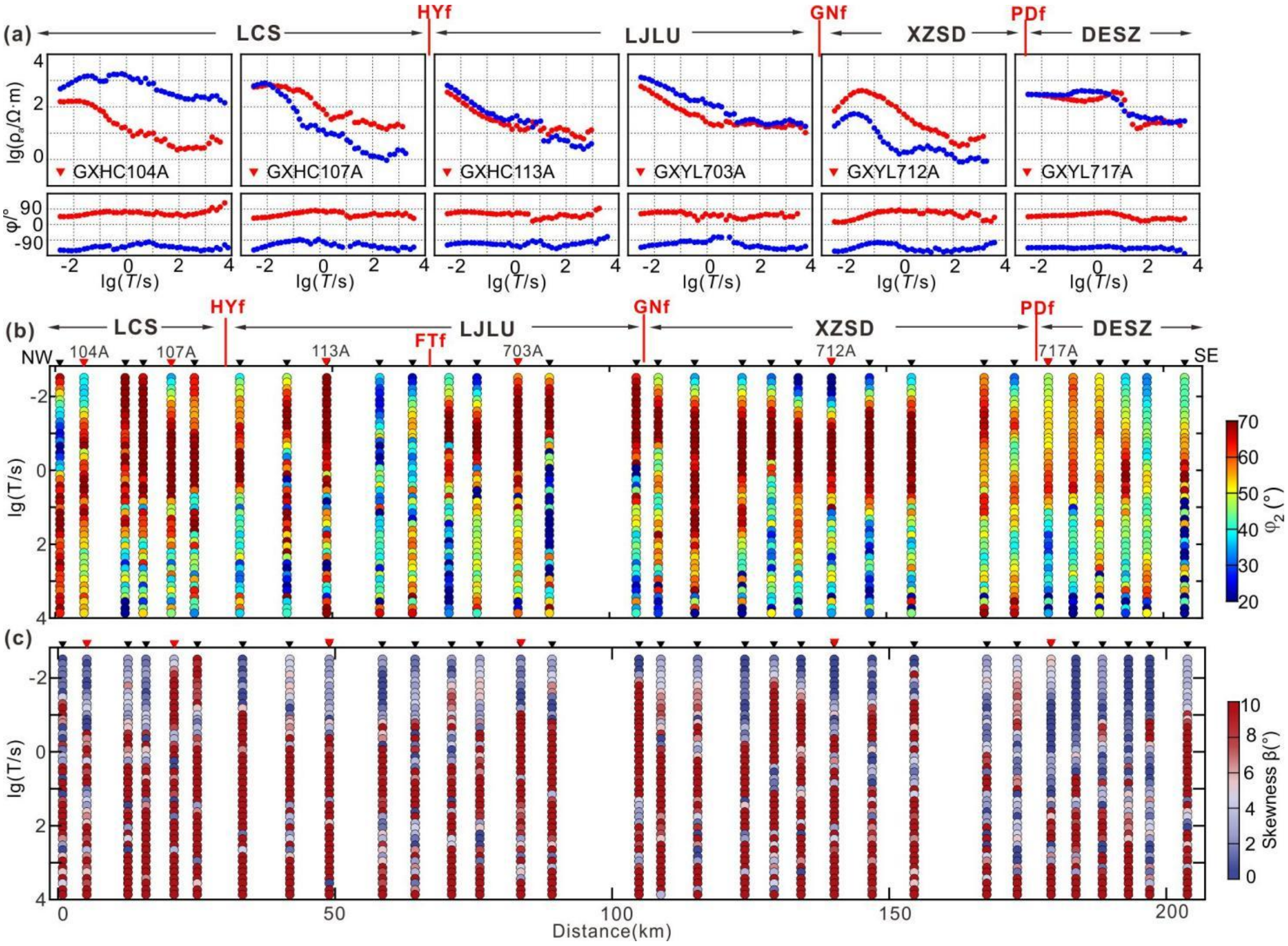

Figure 3 Apparent resistivity and phase curves at six representative MT sites along profile LZ-P (a), profiles of the phase tensor invariant $φ_2$ (b), and the 2-D deviation $|β|$ (c).

LHD, Luocheng-Huanjiang Depression; CNGD, Central-Northeastern Guangxi Depression; DESZ, Dayaoshan Epicontinental Subsidence Zone; HYf, Hechi-Yizhou fault; GNf, Guilin-Nanning fault; PDf, Pingxiang-Dali fault. FTf, Futang fault.

The directions and magnitudes of real induction arrows reflect the lateral heterogeneity of the subsurface electrical structure. Following the convention of Parkinson (1962), we plotted the real induction arrows (Figure 4) and examined their spatial distribution at different periods along the profile and their relationship with regional faults. At high frequencies (>10 Hz), the induction arrows exhibit irregular orientations along the profile, indicating strong lateral heterogeneity in the shallow electrical structure. In the frequency range of 0.1–10 Hz, the spatial orientations of the induction arrows show a clear correspondence with the regional fault system, with pronounced directional contrasts near the HYf and PDf. Such contrasts are particularly evident across the FTf, which traverses the Liuzhou earthquake region, where the induction arrows point northwestward on the northwestern side and northeastward on the southeastern side, suggesting the downward extension of the FTf. As the period further increases (at frequencies below 0.1 Hz), the induction arrows gradually shift from northwestward and northeastward to southwestward orientations, indicating the presence of relatively conductive structures southwest of the profile. Meanwhile, pronounced directional contrasts persist near the HYf, GNf, and PDf, suggesting that these faults may extend to considerable depths.

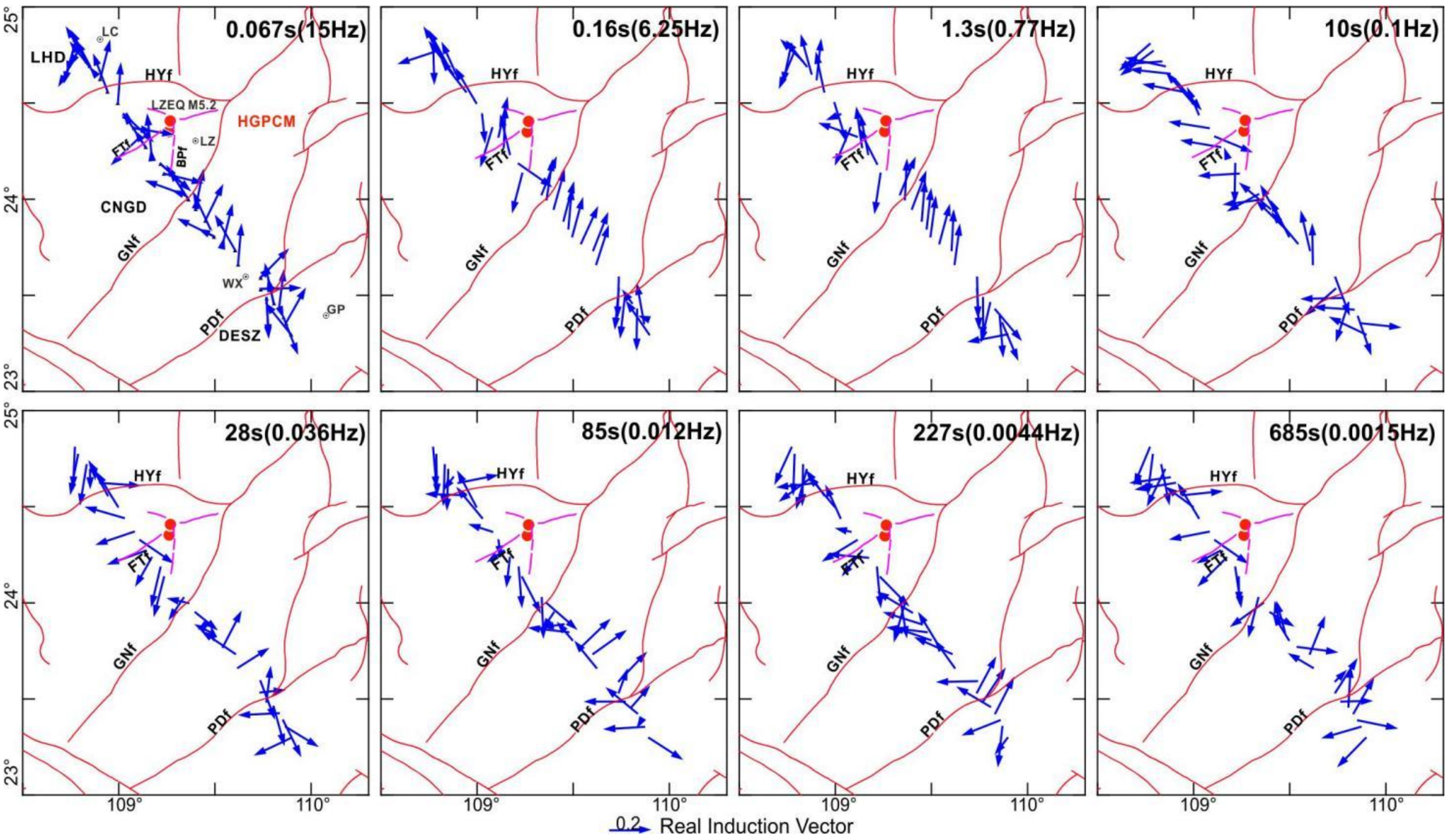

Figure 4 Spatial distribution of real induction arrows at eight representative periods in the study area.HGPCM, Hunan – Guangxi Passive Continental Margin; CNGD, Central Guangxi – Northeastern Guangxi Depression;HYf, Hechi – Yizhou fault; GNf, Guilin – Nanning fault; PDf, Pingxiang – Dali fault; FTf, Futang fault; LZ, Liuzhou; LC, Luocheng; WX, Wuxuan; GP, Guiping;

# 4 Three-Dimensional inversion

The phase-tensor skew analysis reveals a pronounced three-dimensional character of the electrical structure beneath the Liuzhou earthquake swarm region. Accordingly, three-dimensional MT inversion was required to resolve the deep resistivity structure (Egbert and Kelbert, 2012; Liu et al., 2022). Before inversion, strongly noise-contaminated frequency points were identified and assigned larger error floors to reduce their contribution to the inversion (Chen et al., 2004). To limit the number of model cells and improve computational efficiency, the inversion grid was rotated by $-58^\circ$ relative to geographic north (Tietze and Ritter, 2013; Liu et al., 2024). The three-dimensional mesh was discretized in both the horizontal and vertical directions. Within the central model region, horizontal cells were $3.1 \times 3.1$ km, comprising 5 cells in the X direction and 67 cells in the Y direction. Ten padding cells were added outward from the core region, with their dimensions increasing geometrically by a factor of 1.5. Because topographic relief across the study area is relatively small, topography was not incorporated into the inversion. In the vertical direction, the uppermost layer was set to a thickness of 20 m, and layer thickness increased progressively with depth. Growth factors were 1.2 at 0-0.5 km, 1.1 at 0.5-1 km, 1.05 at 1-15 km, 1.1 at 15-150 km, and 1.2 at 150-500 km. This configuration resulted in a total of 87 vertical layers. The resulting model discretization is illustrated in Figure 5. The inversion included apparent resistivity and impedance phase data at 41 frequencies between 320 and 0.000137 Hz from all 32 sites along profile LZ-P. A homogeneous half-space with a resistivity of 500 $\Omega\cdot$m was adopted as the initial model. Error floors were set to 10% for apparent resistivity and 2.86 ° for impedance phase. During inversion, the regularization parameter was updated automatically from an initial value of 5000. The inversion was terminated once this parameter decreased below $10^{-8}$. The smoothing parameters in all three spatial directions were set to 0.3. After 134 iterations, the inversion converged to an overall root-mean-square (RMS) misfit of 1.64 (Figure 6). Supplementary Material 1 presents a comparison of different 3-D inversion schemes, focusing on the effects of different data types and topography on the inversion results. Supplementary Material 2 presents a series of sensitivity tests designed to evaluate the depth resolution of the resistivity model, the robustness of the identified upper-crustal anomalies, and the reliability of the off-profile resistivity structure in the earthquake source region.

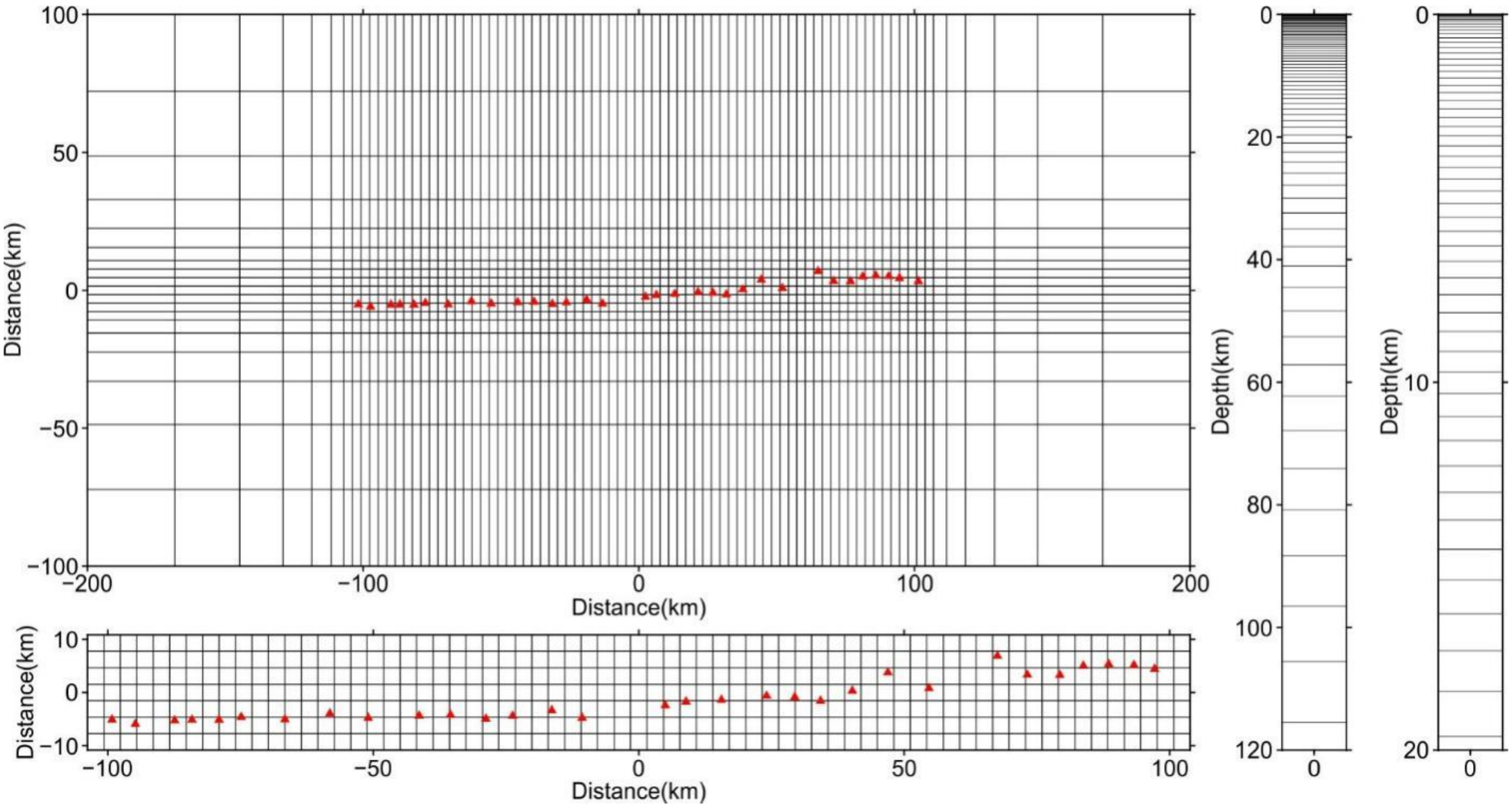

Figure 5 Mesh discretization of the 3D inversion model along the profile.
(a) Horizontal mesh; (b) horizontal mesh in the core region; (c) vertical mesh within 120 km depth; (d) vertical mesh within 20 km depth.

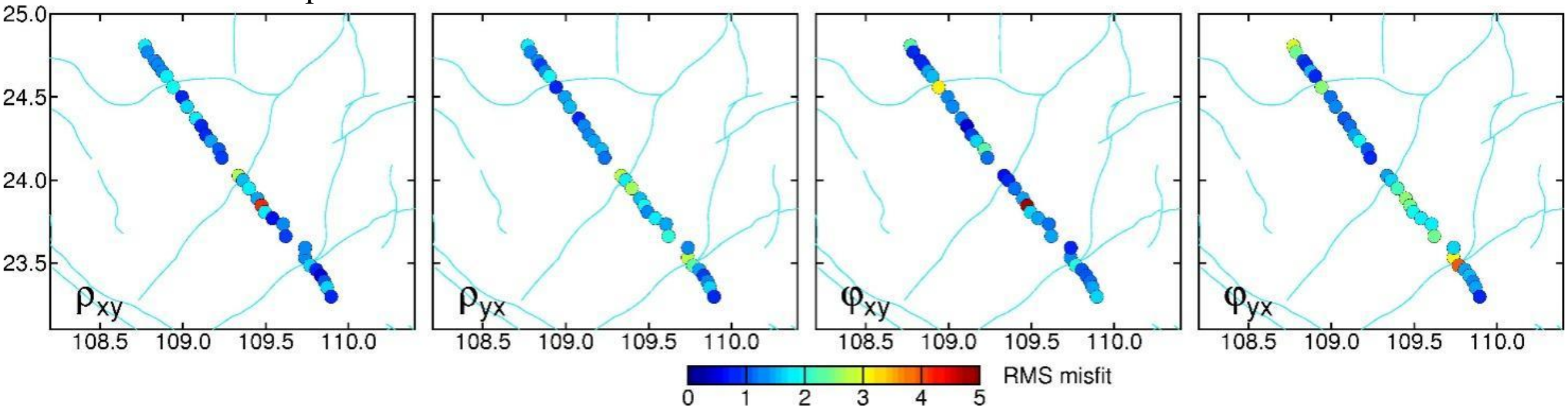

Figure 6 Distribution of RMS data misfits.

# 5 Conclusions and Discussion

## 5.1 Deep Tectonic Setting of the Liuzhou Earthquake Swarm

Figure 7a shows the NW-SE magnetotelluric resistivity section across the Liuzhou earthquake swarm region, together with an enlarged section through the source area. Beneath the Luocheng–Huanjiang Depression (LHD) and northwestern Central-Northeastern Guangxi Depression (CNGD), the regional profile shows a widespread conductive layer at depths of 0-2 km. This shallow conductor overlies a resistive layer that extends to a depth of approximately 5 km. Near several faults, the resistive layer is locally interrupted by conductive anomalies. This pattern suggests that the shallow electrical structure may reflect the combined influence of sedimentary strata, karst fractures, and fault damage zones. At greater depth, a conductor beneath the LHD and northwestern CNGD terminates against a resistive body west of the Guilin–Nanning fault (GNf). The resistive body extends downward into the middle crust. In the southeastern CNGD, another resistive body occupies the uppermost 5 km and is underlain by a stratiform conductive layer. Conductive zones within the upper crust are also associated with the Hechi–Yizhou fault (HYf), Guilin–Nanning fault (GNf), and Pingxiang–Dali fault (PDf).

The Liuzhou earthquake swarm lies within a structural transition zone between the Hechi–Yizhou fault (HYf) and the Guilin–Nanning fault (GNf). The seismogenic fault is located near the concealed Futang fault (FTf). As shown in the enlarged resistivity section (Figure 7b), the shallow crust exhibits a complex electrical structure. It comprises a resistive layer, moderately conductive to conductive anomalies, and distinct boundaries between resistive and conductive domains. Beneath the LHD and northwestern CNGD, discrete conductive bodies are embedded in resistive material from the surface to approximately 4 km depth. Shallow conductive boundary zones occur near the Baipeng fault (BPf), and particularly the potentially seismogenic Futang fault (FTf), consistent with the directional characteristics of the real induction arrows described in Section 3.2. Their distribution suggests that fault activity may influence shallow rock damage, fracture development, and fluid accumulation. The Liuzhou earthquake doublet occurs where a deeper conductive layer extends upward toward shallower levels. Both mainshocks are located near resistive-body margins and adjacent transition zones with intermediate to low resistivity.

Most Liuzhou aftershocks occurred at depths of 0–5 km, forming a nearly vertical or slightly northwest-dipping distribution. The densest seismicity is concentrated near the margins of shallow resistive bodies. This spatial pattern suggests that aftershock locations may be governed by contacts between shallow resistive and conductive materials. Relatively rigid resistive bodies may hinder rupture propagation or limit its spatial extent. In contrast, contacts with mechanically weak conductive materials may favor stress concentration and thereby influence the preferential distribution of aftershocks. Focal mechanisms, aftershock distributions, InSAR-derived coseismic deformation, three-dimensional displacement fields, and P-wave velocity structure collectively indicate shallow thrust faulting during the swarm. Generally low P-wave velocities in the source region broadly coincide with shallow conductive boundary zones identified by magnetotelluric inversion(Institute of Geophysics, China Earthquake Administration, 2026). The spatial correspondence between low-resistivity and low-velocity structures suggests the presence of mechanically weak materials in the source region, potentially associated with fault damage zones, sedimentary strata, or karst structures.

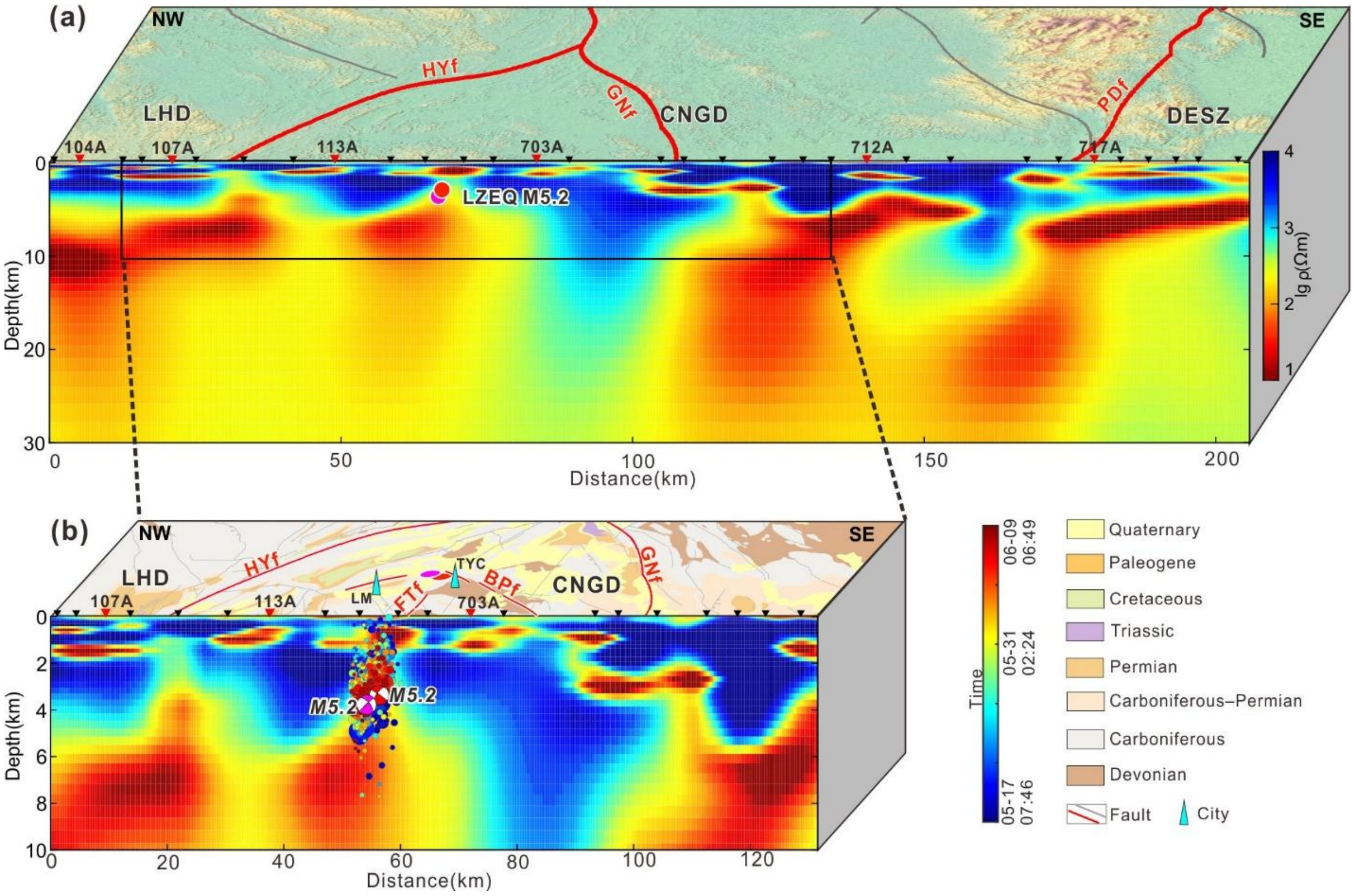

Figure 7 Three-dimensional resistivity structure along profile LZ-P for the 2026 Liuzhou earthquake swarm (a), and shallow electrical structure of the source region with relocated aftershocks (b).

LHD, Luocheng-Huanjiang Depression; CNGD, Central-Northeastern Guangxi Depression; DESZ, Dayaoshan Epicontinental Subsidence Zone; HYf, Hechi-Yizhou fault; GNf, Guilin-Nanning fault; PDf, Pingxiang-Dali fault; FTf, Futang fault; BPf, Baipeng fault. LM, Luoman; TYC, Taiyangcun.

## 5.2 Seismogenic Mechanism of the Liuzhou Earthquake Swarm

Historical destructive earthquakes around Liuzhou have occurred predominantly near the Hechi–Yizhou fault. With a total length of approximately 310 km, this fault zone exhibits variable strikes and a complex internal structure, constituting a major fault system in the Hechi–Liuzhou region (Wu et al., 2020). In contrast, the 2026 Liuzhou doublet occurred within the Central and Northeastern Guangxi Depression (CNGD), more than 20 km south of this fault zone. The hypocenters are concentrated at depths of 1.5–4.5 km, indicating extremely shallow seismicity (Figure 2). Despite their moderate magnitudes, the earthquakes triggered multiple ground collapses and caused casualties, resulting in disproportionately severe damage. These characteristics warrant further investigation into the underlying seismogenic mechanism of the Liuzhou earthquake swarm.

Two episodes of heavy rainfall occurred near the epicentral area before and after the onset of the Liuzhou earthquake swarm. Figure 8 compares rainfall records from the Taiyangcun and Luoman rain gauges, located approximately 7 km west and south of the epicentral area, respectively, with variations in the Liujiang River water level and the temporal evolution of the earthquake swarm from 10 May to 10 June. Following the first episode of heavy rainfall on 15–16 May, the Liujiang River water level rose rapidly, followed by the occurrence of the Liuzhou doublet on 18 May. A second episode of heavy rainfall occurred on 20–21 May, during which the river water level reached another local maximum. These observations reveal a clear temporal association between heavy rainfall and seismic activity in the study area.

Carbonate rocks are widespread in the epicentral area, with well-developed karst fractures and fault damage zones (Figure 2). The pre-earthquake MT results reveal alternating resistive and conductive structures at depths shallower than 1 km, while the Futang fault (FTf) is characterized by a conductive zone extending to greater depths. This conductive fault zone may not only provide preferential pathways for rainfall infiltration, fluid migration, and pore pressure transmission but also represent a mechanically weak zone that may influence rupture propagation and the spatial distribution of the earthquake swarm.

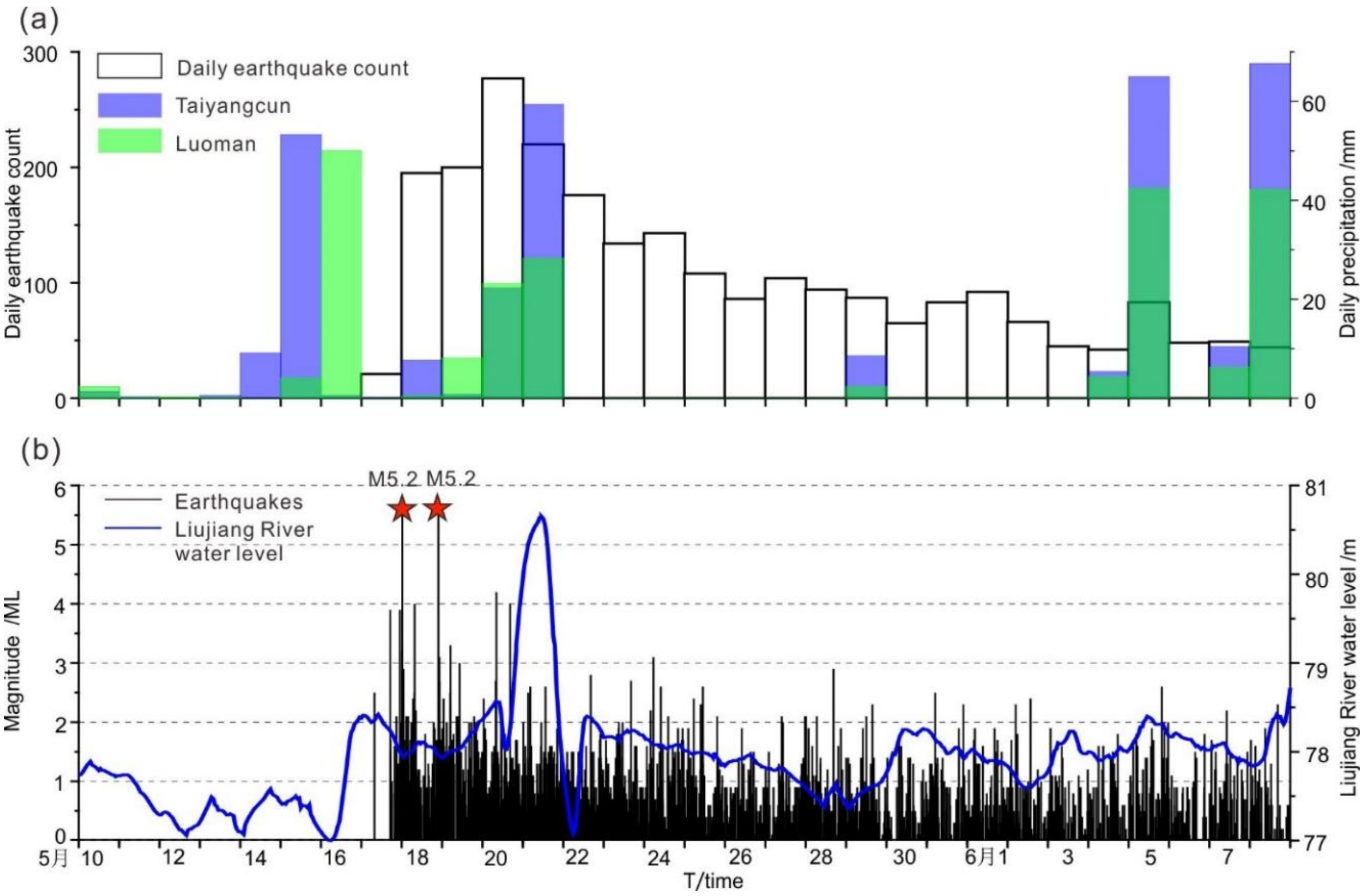

Figure 8. Daily earthquake counts and precipitation at Taiyangcun and Luoman (a), earthquake magnitudes and Liujiang River water level (b).

To quantitatively evaluate the effect of pore pressure diffusion, we employed the pore pressure diffusion front model proposed by Shapiro et al. (1997), $r(t) = \sqrt{4\pi Dt}$, to estimate the hydraulic diffusivity ($D$), where $r(t)$ is the diffusion front distance and $t$ is the elapsed time since the assumed onset of diffusion. Figure 9 compares the theoretical diffusion fronts with the observed spatiotemporal distribution of the Liuzhou earthquake swarm. Most earthquakes fall within the theoretical diffusion front corresponding to a hydraulic diffusivity of 20 $m^2/s$, while the first and second mainshocks lie close to the theoretical diffusion fronts for 15 and 10 $m^2/s$, respectively. These apparent hydraulic diffusivities are comparable to those reported for earthquake swarms in the Yongning–Luguhu region of China (10–20 $m^2/s$; Lei and Wang, 2022) and the karst region of Germany (10 $m^2/s$; Hainzl et al., 2013), suggesting that pore fluid pressure diffusion may have contributed to the spatiotemporal evolution of the Liuzhou earthquake swarm.

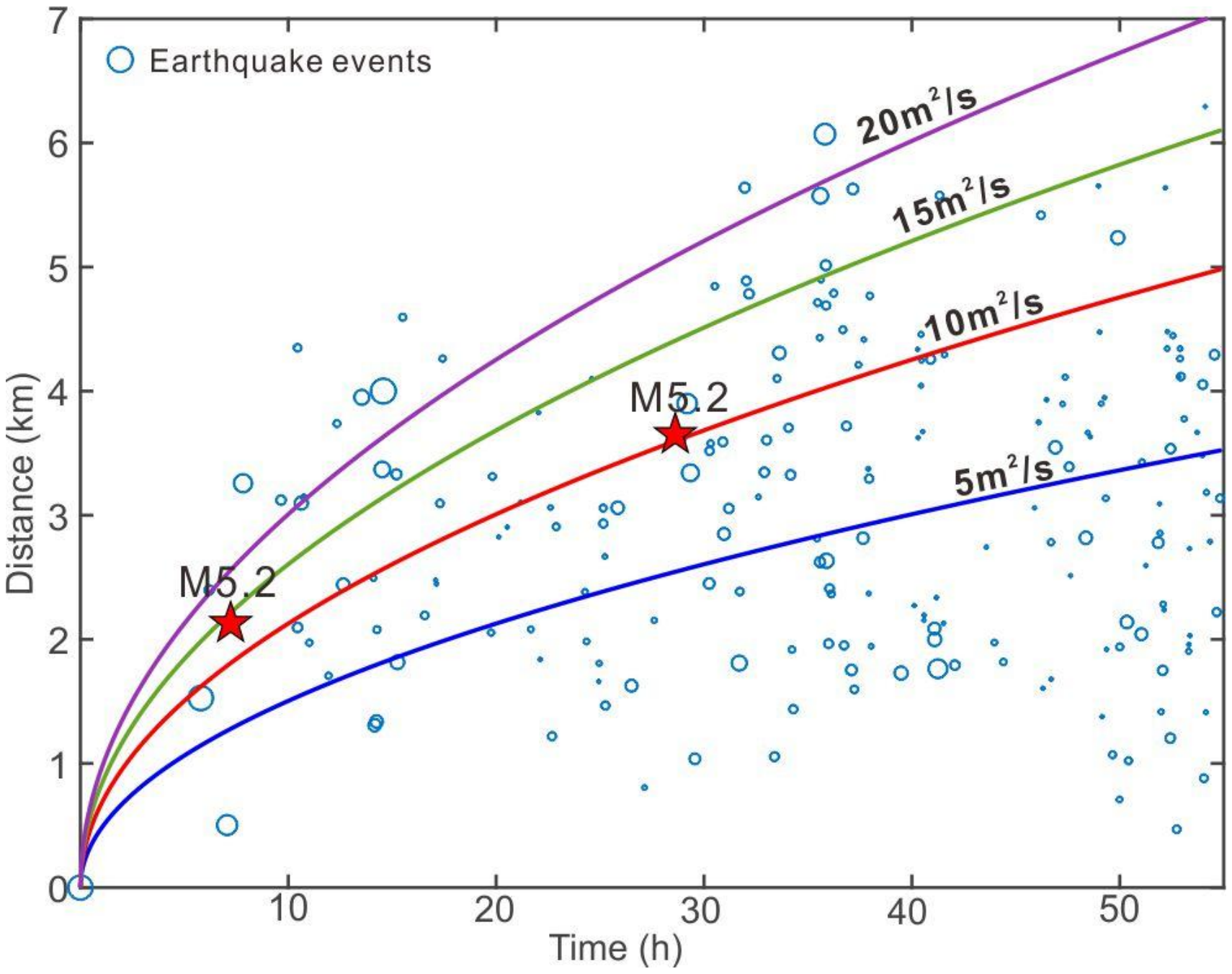

Figure 9. Spatiotemporal migration of the Liuzhou earthquake swarm and theoretical pore pressure diffusion fronts.

We further employed the epidemic-type aftershock sequence (ETAS) model to investigate the potential role of fluids in triggering the Liuzhou earthquake swarm. The ETAS model separates seismicity into clustered activity arising from earthquake-to-earthquake triggering and background seismicity that may be associated with external perturbations, such as changes in fluid pressure (Hainzl and Ogata, 2005; Jiang et al., 2012). Both constant and time-varying background ETAS models were applied to the Liuzhou earthquake sequence by progressively extending the observation window on a daily basis (see Supplementary Material 3 for details). Figure 10 presents the parameter estimates of the two ETAS models for different cumulative observation windows. The time-varying background model yields relatively large values of the logarithmic background seismicity rate slope $\beta$ during the early stage of the swarm, indicating pronounced temporal variations in background seismicity that may be associated with external perturbations, such as changes in fluid pressure. The ETAS fitting results (Supplementary Material S3.3) show that the background seismicity rate ($\mu$) estimated by the constant-background model is 2.925 events/day, while the initial background seismicity rate ($\mu_0$) estimated by the time-varying background model is 3.23 events/day. These values are comparable to the background seismicity rate ($\mu$) during periods of enhanced fluid-induced seismicity in the Three Gorges Reservoir region (approximately 3 events/day; Jiang et al., 2012), suggesting that subsurface fluid activity and associated pore pressure variations may have contributed to the triggering and evolution of the Liuzhou earthquake swarm.

In summary, the Liuzhou earthquake swarm exhibits a clear temporal association with heavy rainfall, while the contacts between resistive and conductive bodies may favor local stress concentration. The hydraulic diffusivity estimates and ETAS modeling results are consistent with a potential fluid-triggering mechanism. Under the regional tectonic stress regime, rainfall-derived fluids may migrate downward through karst fractures and the conductive damage zone associated with the Futang fault, increasing pore pressure and reducing the effective normal stress on pre-existing faults, thereby promoting fault instability and facilitating the occurrence of the shallow, clustered earthquake swarm (see Sections S3.3–S3.4 of the Supplementary Material 3 for detailed results, model evaluation, and sensitivity analyses).

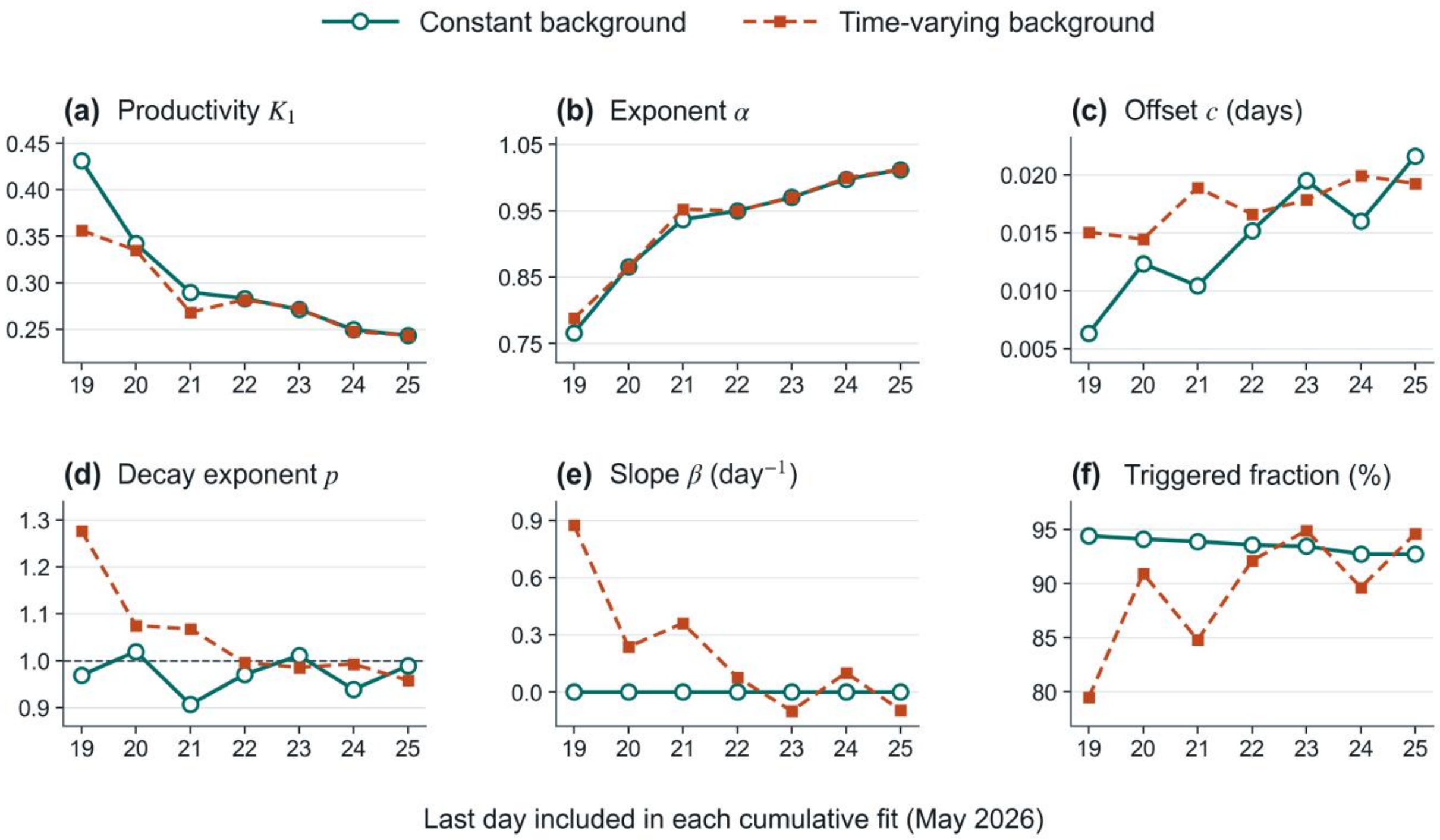

Figure 10. Cumulative estimates for the temporal ETAS models with constant and time-varying background rates. Each fitting window starts on 17 May 2026 and includes the full day indicated on the horizontal axis. (a) First-day productivity, (b) productivity exponent, (c) time offset, (d) decay exponent, with the dashed line at $p = 1$, (e) slope of the log background rate and (f) estimated fraction of triggered earthquakes over the entire fitting window.

## 5.3 Comparison of Seismogenic Environments of Moderate-to-Large Intraplate Earthquakes in South China

Although the southern South China Block lies far from active plate boundaries and present-day tectonic deformation is relatively weak, its lithosphere records a long history of continental amalgamation and subsequent tectonic reactivation. In southwestern South China, MT imaging has revealed a lithospheric-scale conductive structure interpreted as the western segment of the Precambrian suture between the Yangtze and Cathaysia blocks, which was subsequently reactivated during the opening and closure of the Paleo-Tethys Ocean (Xu et al., 2023). Such inherited and repeatedly reworked lithospheric structures provide an important regional framework for the pronounced crustal heterogeneity observed today.These episodes produced widespread deep-seated faults, igneous bodies, sedimentary basins, and karst terrains, contributing to pronounced crustal heterogeneity. Accordingly, moderate-to-large intraplate earthquakes in South China cannot always be attributed to simple slip along a single active fault. Rather, their development commonly involves interactions between mechanically strong and weak crustal domains, reactivation of deep-seated faults, localized thermal fluid activity, and regional tectonic stress. Figure 11 compares the regional tectonic settings and deep electrical structures of the Lingshan *M*6¾, Beiliu *M*5.2, and Liuzhou *M*5.2 source regions in Guangxi. This comparison provides important constraints on both the shared and contrasting seismogenic conditions of these earthquakes.

The 1936 Lingshan *M*6¾ earthquake is the largest earthquake recorded in inland South China. Electromagnetic imaging (Figure 11d; see profile LS-P in Figure 11a for station locations) reveals a heterogeneous crustal structure characterized by resistive blocks, conductive zones, and deep-seated faults. The Fangcheng–Lingshan Fault displays a flower-like geometry in the upper crust and extends downward as a southeast-dipping electrical boundary, forming a crust–mantle-scale ductile shear zone. The earthquake source region is located within a brittle, resistive body characterized by a low strain rate. Under the combined effects of regional WNW–ESE-oriented tectonic stress and deep thermally driven processes, this brittle upper-crustal body likely acted as the principal domain of tectonic stress accumulation. Once the accumulated stress exceeded the local rock strength, unstable dextral strike-slip rupture occurred along the mechanically weaker eastern branch of the Fangcheng–Lingshan Fault within a moderately resistive zone, generating the Lingshan earthquake (Zhou et al., 2024; Yan et al., 2023).

The 2019 Beiliu *M*5.2 earthquake occurred within the Yunkai magmatic arc, a region that has experienced multiple episodes of tectonomagmatic modification and hosts a relatively high concentration of moderate-to-large earthquakes in southern South China. Electromagnetic imaging (Figure 11c; see profile BL-P in Figure 11a for station locations) reveals a mushroom-shaped resistive structure at depth, consisting of a rigid resistive core flanked by conductive zones that may represent damaged or mechanically weakened materials. The Beiliu earthquake occurred near a resistivity boundary along the margin of this rigid body. Previous studies have interpreted the event as resulting from newly formed conjugate fractures generated by the combined effects of ductile shearing along bounding faults and deep mantle-derived magmatic activity (Yan et al., 2023).

In contrast to the Lingshan and Beiliu earthquakes, whose seismogenesis was closely associated with deep-seated structures and mechanical contrasts at depth, the Liuzhou swarm is characterized by much shallower focal depths and a pronounced karst setting (Figure 11b; see profile LZ-P in Figure 11a for station locations). Its hypocenters are concentrated in the shallow upper crust. The shallow conductive anomalies may represent water-bearing fractures, karst conduits, fault damage zones, or other mechanically weakened materials, whereas the adjacent resistive bodies likely correspond to relatively intact and competent rock masses. Under approximately NW–SE-oriented maximum compressive stress, differential deformation and stress concentration along the boundaries between resistive blocks and conductive weak zones may have promoted localized thrust rupture along the Futang fault and adjacent concealed damage zones, producing the shallow earthquake swarm. Following the earthquakes, strong ground shaking, rainfall infiltration, and fluctuations in Liujiang River level may further destabilize karst cavities, underground river conduits, and unconsolidated surficial deposits, thereby increasing the potential for collapse, ground subsidence, and locally amplified earthquake damage.

These comparisons indicate that intraplate earthquakes in South China occur within a regional tectonic framework controlled by crustal stress and inherited fault systems, but their seismogenic expression is strongly modulated by local crustal structure. For the Lingshan and Beiliu earthquakes, deep structural systems and mechanical contrasts between relatively strong and weak domains appear to exert first-order control on the development of moderate-to-large earthquakes. In the Liuzhou karst region, by contrast, shallow secondary faults, karst-related weak zones, and competent resistive blocks may interact under regional tectonic loading to localize stress and promote shallow earthquake swarms of approximately magnitude 5, even where major active faults are not clearly expressed at the surface.

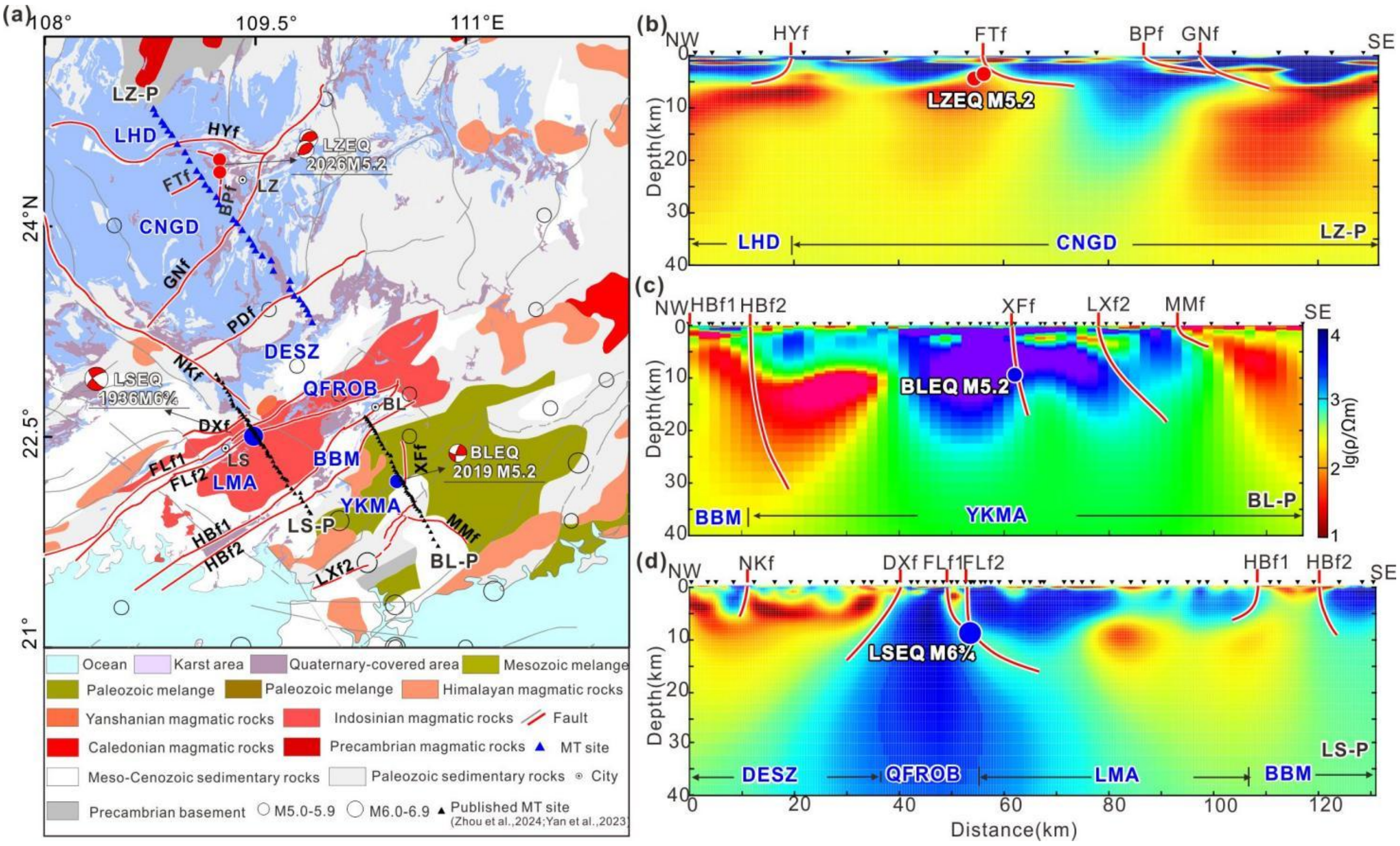

Figure 11. Comparison of resistivity structures beneath typical moderate-to-strong earthquake source regions along the southwestern margin of the South China Block. (a) Regional geological setting and distribution of magnetotelluric (MT) sites; (b) resistivity structure of the source region of the 2026 Liuzhou M5.2 earthquake; (c) resistivity structure of the source region of the 2019 Beiliu M5.2 earthquake (modified from Yan et al., 2023); (d) resistivity structure of the source region of the 1936 Lingshan M6¾ earthquake (modified from Zhou et al., 2024).

LHD, Luocheng-Huanjiang Depression; DESZ, Dayaoshan Epicontinental Subsidence Zone; QFROB, Qinzhou-Fangcheng Remnant Ocean Basin; LMA, Liuwandashan Magmatic Arc; BBM, Bobai Massif; YKMA, Yunkai Magmatic Arc; HYf, Hechi-Yizhou fault; FTf, Futang fault; BPf, Baipeng fault; GNf, Guilin-Nanning fault; PDf, Pingxiang-Dali fault; NKf, Nandan-Kunlunguan fault; DXf, Dongzhong-Xiaodong fault; FLf1, western branch of the Fangcheng-Lingshan fault; FLf2, eastern branch of the Fangcheng-Lingshan fault; HBf1, western branch of the Hepu-Beiliu fault; HBf2, eastern branch of the Hepu-Beiliu fault; XFf, Xinfeng fault; LXf2, eastern branch of the Lianjiang-Xinyi fault; MMf, northern margin fault of the Maoming Basin; LZ, Liuzhou; LS, Lingshan; BL, Beiliu; LZEQ, Liuzhou earthquake; LSEQ, Lingshan earthquake; BLEQ, Beiliu earthquake.

# 6. Conclusions

By integrating broadband magnetotelluric imaging with earthquake relocation, focal mechanisms, regional tectonics, and hydrogeological observations, we investigated the seismogenic environment of the 2026 Liuzhou *M*5.2 earthquake swarm and compared it with the 1936 Lingshan *M*6¾ and 2019 Beiliu *M*5.2 earthquakes. The main conclusions are as follows:

(1) The three-dimensional resistivity model reveals pronounced electrical heterogeneity in the upper crust beneath the Liuzhou earthquake swarm region, characterized by shallow resistive bodies, moderately conductive to conductive anomalies, and distinct resistivity transition zones. Major regional faults exhibit a clear spatial correspondence with pronounced electrical contrasts. The two *M*5.2 mainshocks and densely clustered aftershocks are primarily concentrated along the margins of shallow resistive bodies and adjacent moderately conductive transition zones, suggesting that the interfaces between resistive and conductive domains may constitute favorable sites for local stress concentration and rupture nucleation. Combined with the spatial distribution of aftershocks, thrust-type focal mechanisms, and local fault geometry, these observations suggest that the Futang fault and its adjacent concealed damage zones may constitute important seismogenic structures of the earthquake swarm.

(2) The 2026 Liuzhou extremely shallow earthquake swarm occurred within the Central and Northeastern Guangxi Depression (CNGD), south of the Hechi–Yizhou fault, and caused disproportionately severe damage despite its moderate magnitudes. The temporal evolution of the swarm broadly corresponds to two episodes of heavy rainfall and variations in the Liujiang River water level. MT imaging reveals a conductive damage zone associated with the Futang fault, which may provide preferential pathways for fluid migration. Hydraulic diffusivity estimates and ETAS modeling suggest the potential involvement of pore pressure perturbations in the evolution of the swarm. Under the regional tectonic stress regime, rainfall-driven fluid infiltration through karst fractures and fault damage zones may increase pore pressure and reduce fault strength, thereby facilitating fault instability and triggering the shallow, clustered earthquake swarm.

(3) The Lingshan M6¾, Beiliu *M*5.2, and Liuzhou *M*5.2 earthquakes are all associated with pronounced electrical heterogeneity and boundaries between mechanically contrasting crustal domains, but their seismogenic environments differ substantially. The Lingshan earthquake is associated mainly with a deep-seated fault system, a brittle resistive body, and deep thermally driven processes; the Beiliu earthquake with a deep resistive body in the Yunkai magmatic arc and thermal–magmatic activity; and the Liuzhou swarm with shallow resistivity boundaries and adjacent concealed faults in a karst setting. These differences indicate that moderate-to-strong intraplate earthquakes in the southwestern South China Block cannot be described by a single seismogenic model, but instead reflect the combined influence of regional tectonic stress, inherited fault systems, crustal mechanical heterogeneity, and locally variable fluid conditions.

**Acknowledgments:** This study was jointly supported by the National Natural Science Foundation of China (Grant No. 42374098) and the National Nonprofit fundamental research grant of China, Insti- tute of Geology, China Earthquake Administration (IGCEA2404). We thank Prof. Xiaobin Chen from the National Institute of Natural Hazards, Ministry of Emergency Management of China, for providing the toPeak visualization software system for three-dimensional magnetotelluric inversion, which greatly facilitated the 3-D inversion and visualization. Some figures in this study were produced using the Generic Mapping Tools (GMT; Wessel et al., 2013). The 3-D inversions were performed on the supercomputer at the Institute of Geology, China Earth- quake Administration, and we would like to thank them for their assistance.

***Supporting Information for***

# Differential Seismogenic Models of Moderate-to-Strong Earthquakes in the Southwestern South China Block: Evidence from Deep Electrical Structure Imaging of Three Typical Earthquakes in Guangxi

Xiaoyu Lou[1#], Sha Li[2,3#], Yan Zhan[1*], Bin Zhou[4*], Jiawei Li[5], Xuehua Liu[1,6], Lei Li[2,3], Chunheng Yan[2,3], Shan Su[2,3], Jingzhong Zeng[2,3]

[1] *State Key Laboratory of Earthquake Dynamics and Forecasting, Institute of Geology, China Earthquake Administration, Beijing 100029, China*

[2] *Earthquake Agency of Guangxi Zhuang Autonomous Region, Nanning 530022, China*

[3] *Beihai Weizhou Island Marine Geophysics Observation and Research Station of Guangxi, Nanning 530022, China*

[4] *Sichuan Earthquake Agency, Chengdu 610041, China*

[5] *Institute of Risk Analysis, Prediction and Management (Risks-X), Academy for Advanced Interdisciplinary Studies, Southern University of Science and Technology (SUSTech), Shenzhen 518055, China*

[6] *Geophysical Exploration Center, China Earthquake Administration, Zhengzhou 450002, China*

# These authors contributed equally to this work

*Corresponding authors: E-mail: zhanyan@ies.ac.cn, dztzb@163.com

## Contents of the Supplementary Material

# Supplementary Material 1: Comparison and Analysis of Different 3-D Inversion Schemes

## S1.1 Comparison of Inversions Using Different Data Types

Previous studies have indicated that the diagonal components of the impedance tensor (Zxx and Zyy) generally have smaller amplitudes than the off-diagonal components (Zxy and Zyx) and may therefore have lower signal-to-noise ratios in the presence of electromagnetic noise. Poor-quality diagonal components may adversely affect 3-D inversion results (Newman et al., 2008; Cui and Chen, 2023; Cai et al., 2023). In addition, the tipper data at some MT stations in the study area exhibit considerable scatter, abrupt variations, and large observational errors (Figure S1-2). To evaluate the effects of different data types on the inversion results, three sets of 3-D inversions were conducted using the apparent resistivity and impedance phase of the off-diagonal components (RP), the full impedance tensor (Z4), and the full impedance tensor combined with tipper data (Z4T), denoted as M1, M2, and M3, respectively. All three inversions used a homogeneous half-space of 500 $\Omega \cdot m$ as the initial model, with identical horizontal and vertical mesh discretization. For the RP inversion, the error floors for apparent resistivity and impedance phase were set to 10% and 2.86°, respectively. For the Z4 and Z4T inversions, the error floors were set to 10% for the diagonal components (Zxx and Zyy) and 5% for the off-diagonal components (Zxy and Zyx), while the error floor for the tipper components was set to 0.02. The three models achieved final RMS misfits of 1.64, 4.43, and 8.50 after 134, 60, and 38 iterations, respectively. Because the data types and error floor definitions differ among the three inversions, their RMS misfits cannot be directly compared.

A comparison of the resistivity cross-sections obtained from the three inversions (Figure S1-1) shows that all three models exhibit alternating resistive and conductive structures at shallow depths to some extent. However, considerable differences exist in the resistivity values, spatial geometries, and downward extensions of the major resistivity anomalies. Compared with the RP model, the downward extensions of the conductive anomalies C1 and C2 are considerably reduced in the Z4 and Z4T models. Moreover, a pronounced deep resistive anomaly appears at approximately 150–175 km along the profile in the Z4T model. The curve-fitting results (Figure S1-3) indicate that the predicted responses of the RP model fit the observed data better, whereas the Z4 and Z4T models exhibit relatively poorer fits. According to Cui and Chen (2023), using fewer data types in the inversion provides better constraints on the model. Although incorporating multiple data types allows them to be fitted simultaneously, the quality of the fit may deteriorate. Our inversion results are consistent with this conclusion. Therefore, considering the quality of the observed data, the data-fitting performance, and the spatial distribution of the major resistivity structures, the RP inversion model was ultimately selected for subsequent analysis and interpretation.

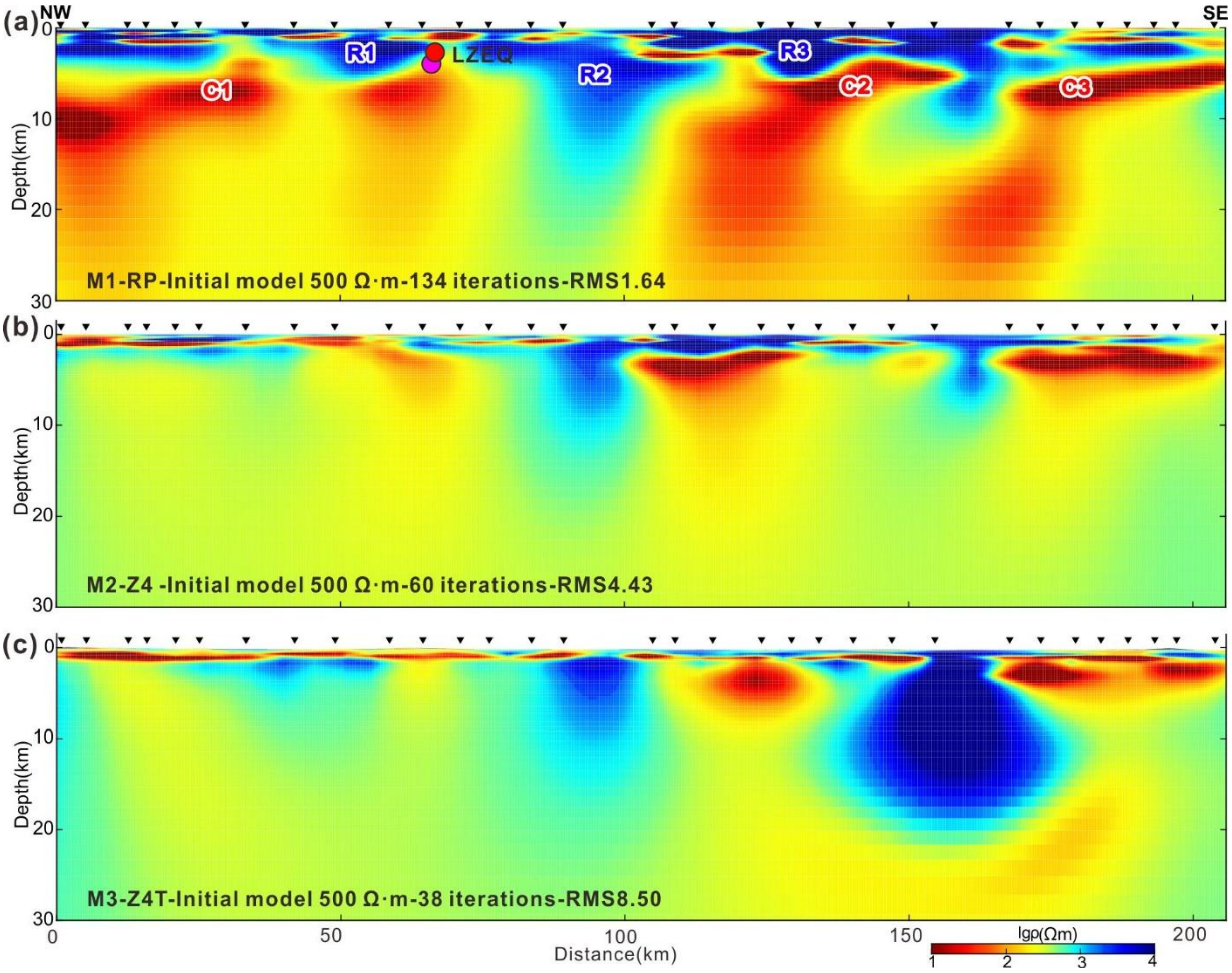

Figure S1-1. Comparison of 3-D resistivity models obtained using different inversion data types. (a) Inversion of off-diagonal apparent resistivity and impedance phase data (RP, M1); (b) inversion of the full impedance tensor (Z4, M2); (c) joint inversion of the full impedance tensor and tipper data (Z4T, M3). Black inverted triangles indicate MT stations.

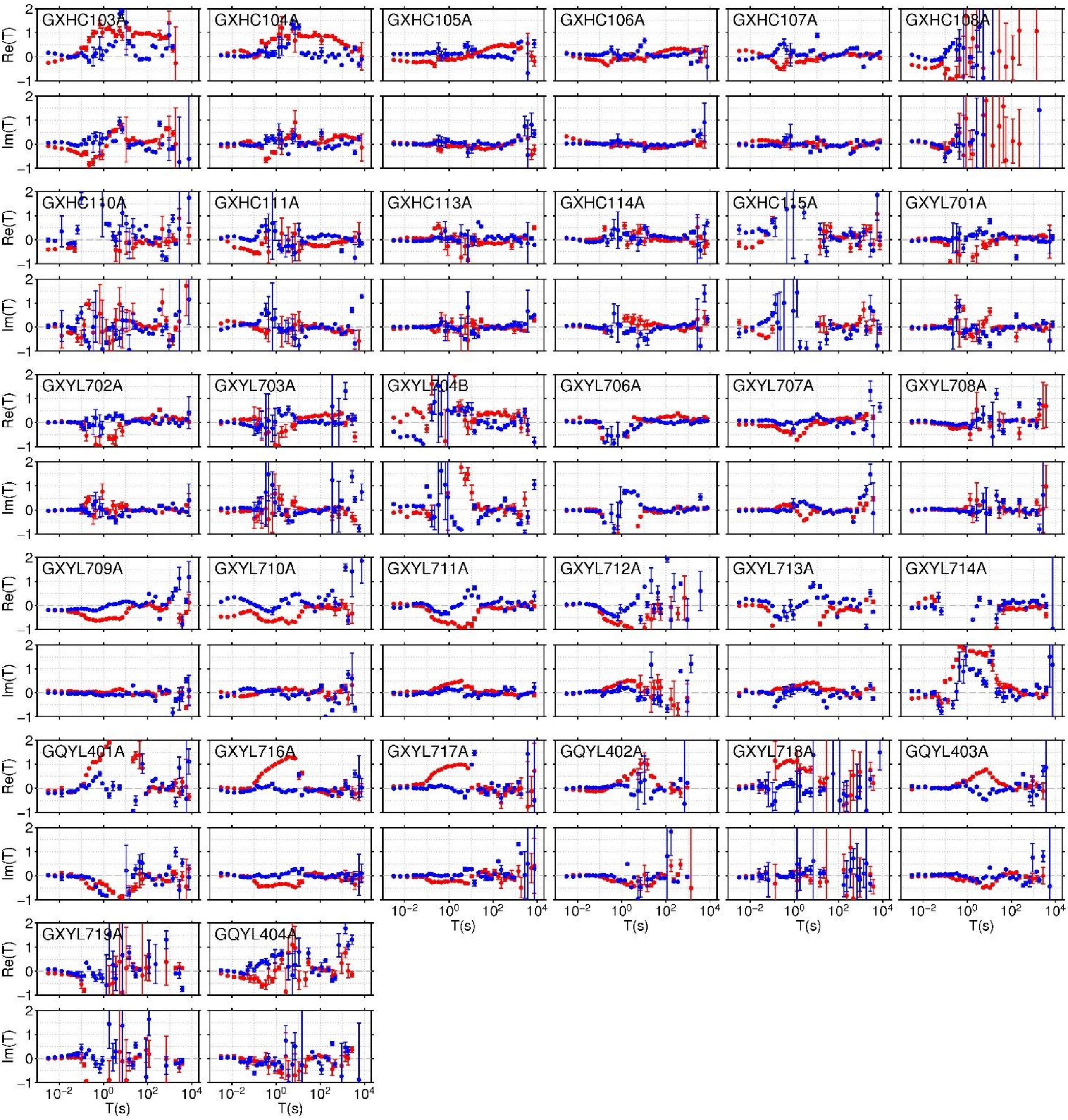

Figure S1-2. Real and imaginary components of the tipper as a function of period for the 32 MT stations in the study area. Error bars indicate the uncertainties in the observed data.

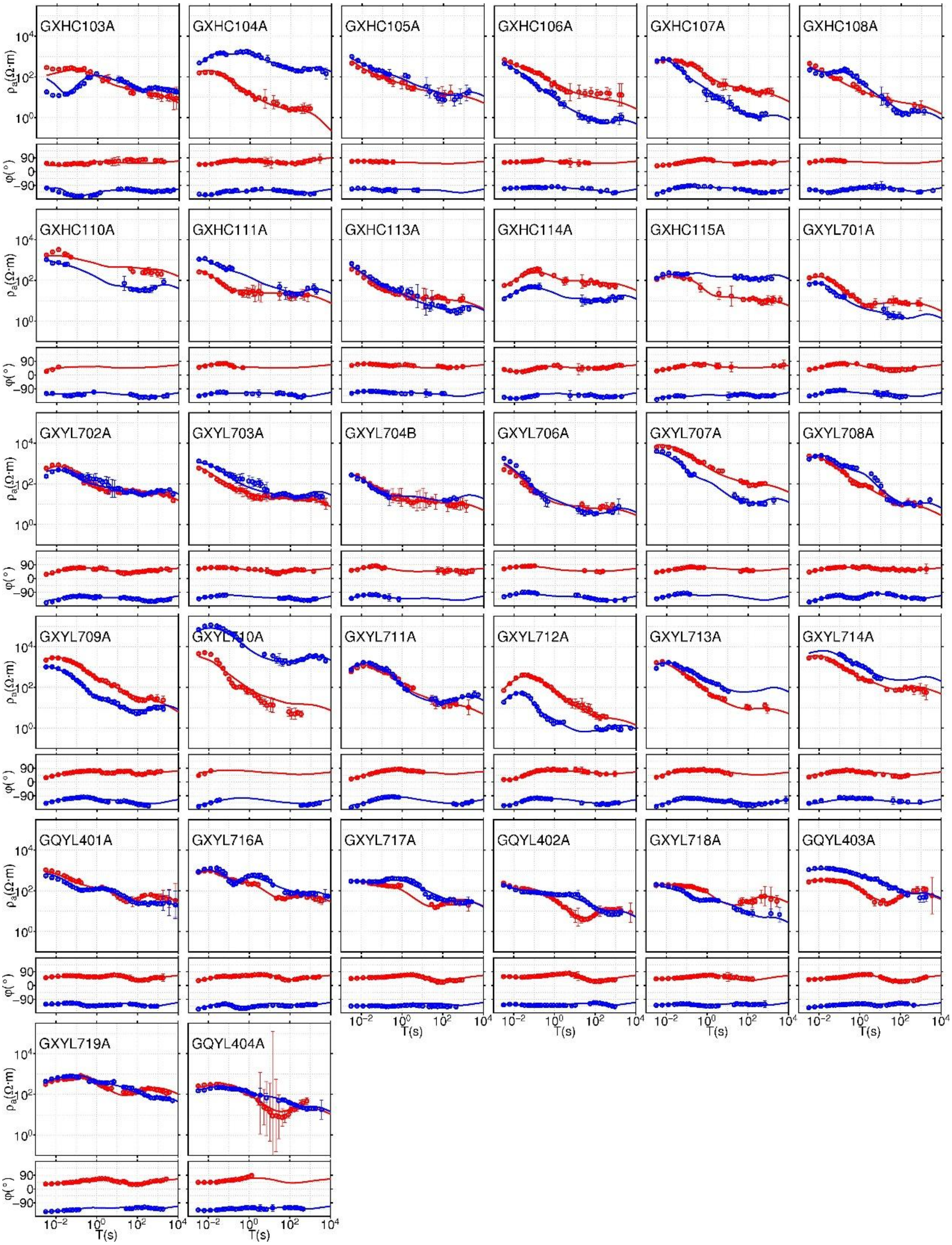

Figure S1-3 Comparison between the responses calculated from the 3-D MT inversion model along profile LZ-P (solid curves) and the observed data (discrete points). Red denotes the XY component, and blue denotes the YX component.

## S1.2 Effects of Topography on Inversion Results

The study area is characterized by typical karst landforms, where local topographic variations may affect MT responses and the recovery of shallow resistivity structures. The topographic profile along the MT transect (Figure S1-4a) shows a maximum elevation difference of approximately 400 m, which is much smaller than the spatial scale of the major crustal resistivity structures investigated in this study. However, considering that this study also focuses on the shallow resistivity structures in the earthquake source region, two 3-D inversions without (M1) and with (M11) topography were conducted to further evaluate the effects of topography on the inversion results. Both inversions used apparent resistivity and impedance phase (RP) data and a homogeneous half-space of 500 $\Omega \cdot m$ as the initial model. The error floors for apparent resistivity and impedance phase were set to 10% and 2.86°, respectively. The thickness of the first layer in the model incorporating topography was set to 20 m, and the same mesh scaling was adopted beneath the topography in both models. M1 and M11 achieved final RMS misfits of 1.64 and 2.08 after 134 and 92 iterations, respectively.

A comparison of the overall resistivity cross-sections (Figure S1-4) shows that M1 and M11 exhibit generally consistent resistivity structures. The major resistive anomalies R1, R2, and R3 and conductive anomalies C1, C2, and C3 are well recovered in both models, with similar spatial locations, overall geometries, and contact relationships between resistive and conductive structures. A further comparison of the shallow resistivity structures in the earthquake source region (Figure S1-5) reveals similar spatial configurations of resistive and conductive structures near the hypocenters, with no significant changes in the overall distribution of the major resistivity boundaries. These results indicate that, under the current data coverage and mesh discretization, topographic variations have a relatively limited influence on the recovery of the major resistivity structures and do not alter our principal interpretations of the resistivity structures in the earthquake source region. Considering both the data fit and the consistency of the major resistivity structures, M1 without topography was selected for further analysis and interpretation.

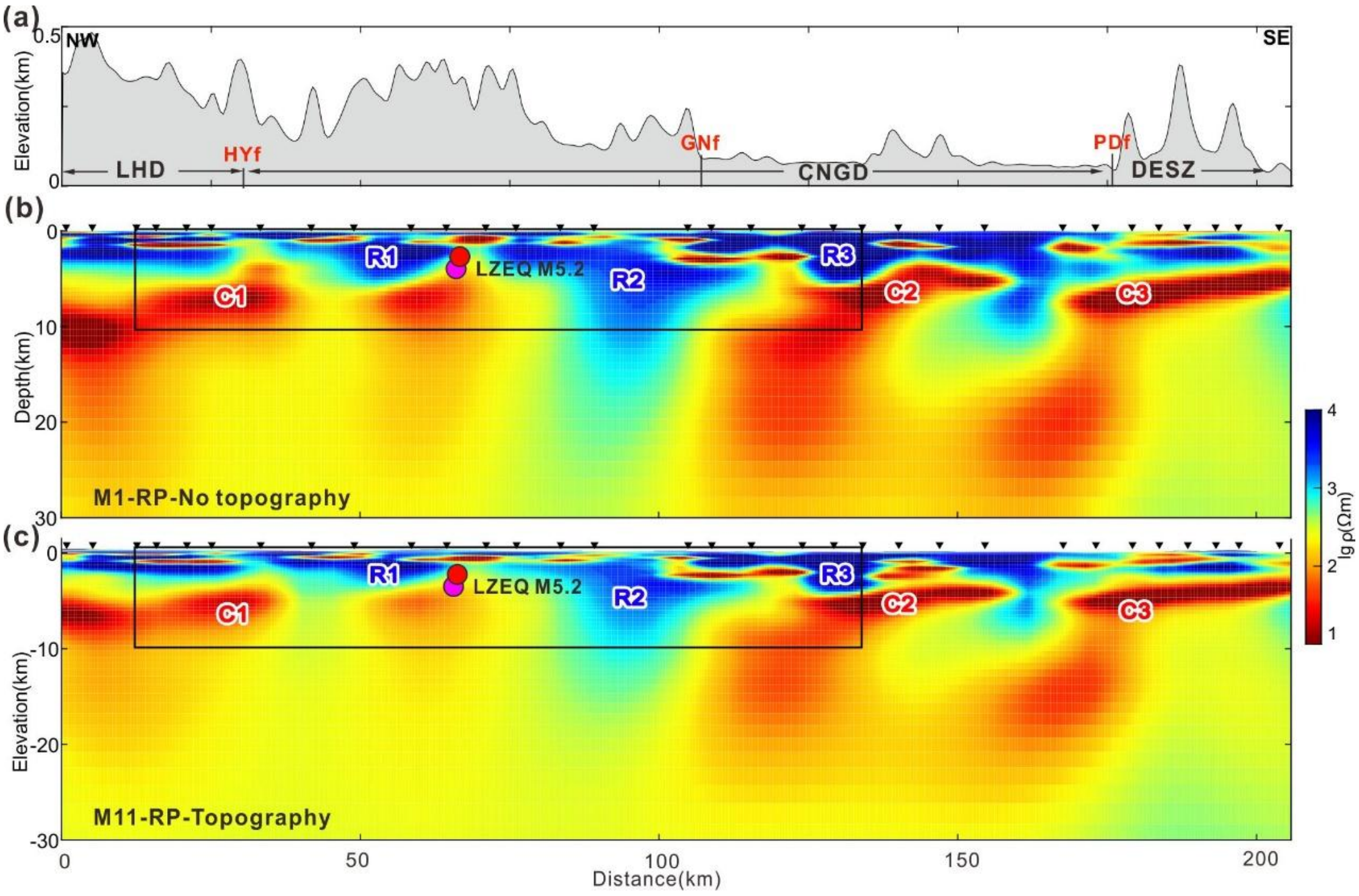

Figure S1-4. Comparison of 3-D resistivity models obtained with and without topography. (a) Topographic profile along the MT transect; (b) inversion model M1 without topography; (c) inversion model M11 with topography. Black rectangles indicate the regions enlarged to show the shallow resistivity structures in the earthquake source region.

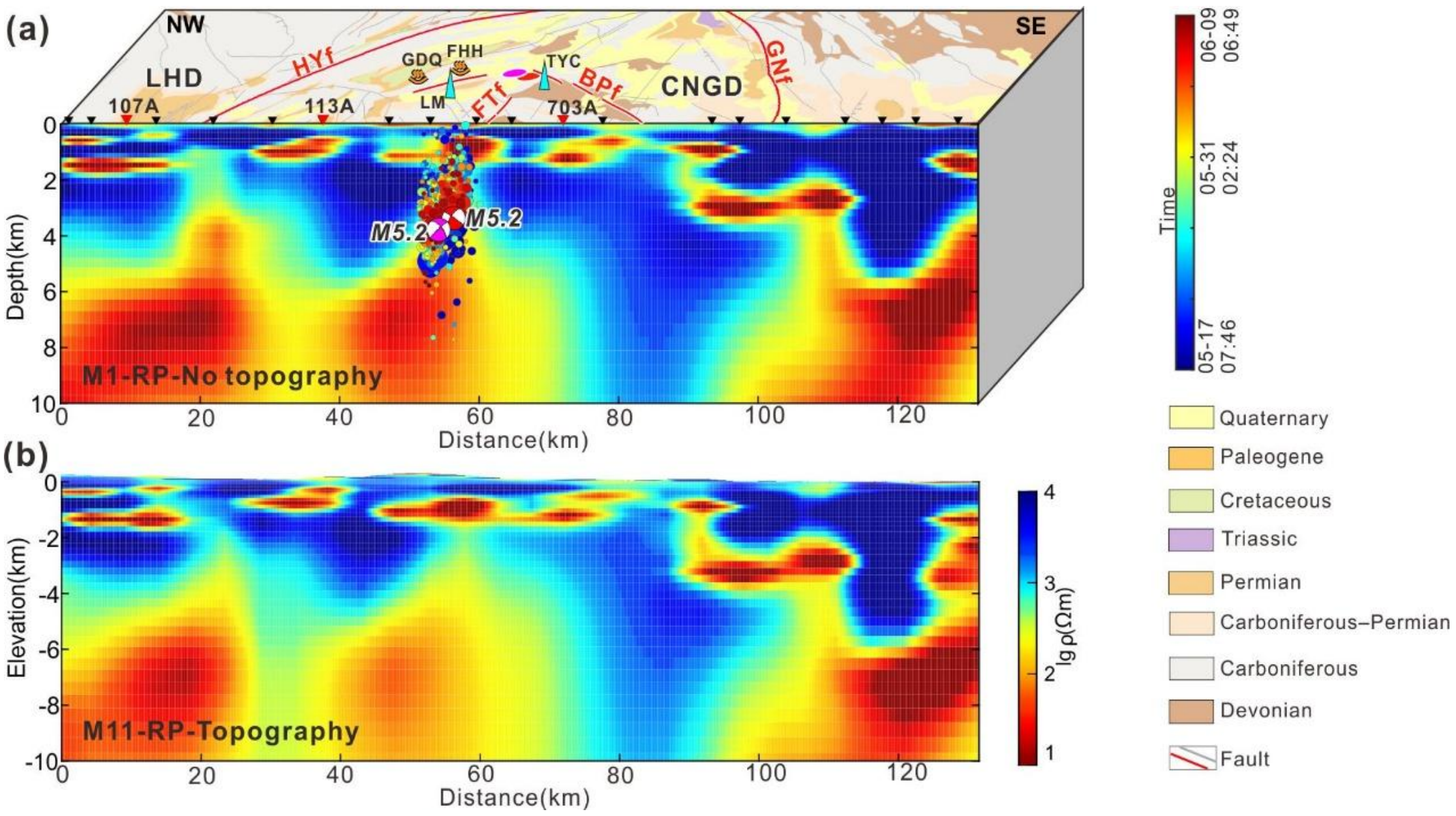

Figure S1-5. Comparison of shallow resistivity structures in the earthquake source region obtained from 3-D inversions with and without topography. (a) Inversion model M1 without topography; (b) inversion model M11 with topography.

# Supplementary Material 2: Model Sensitivity Tests

To evaluate the reliability of the electrical resistivity model obtained from the 3-D inversion, depth sensitivity tests and upper-crustal anomaly sensitivity tests were conducted for the electrical resistivity model along profile LZ-P.

## S2.1 Depth sensitivity test

To evaluate the reliability of the depth constraint provided by the MT data, depth thresholds of 20, 30, and 40 km were successively applied. The inverted model below each threshold depth was replaced by the initial model with a resistivity of 500 $\Omega \cdot m$, and forward modeling was then performed to examine the relative changes in the root-mean-square (RMS) misfit. The results (Figure S2-1) show that noticeable changes in RMS misfit remain even when the resistivity structure below 40 km is replaced. Therefore, we conservatively restrict our interpretation of the resistivity model to structures above 30 km depth..

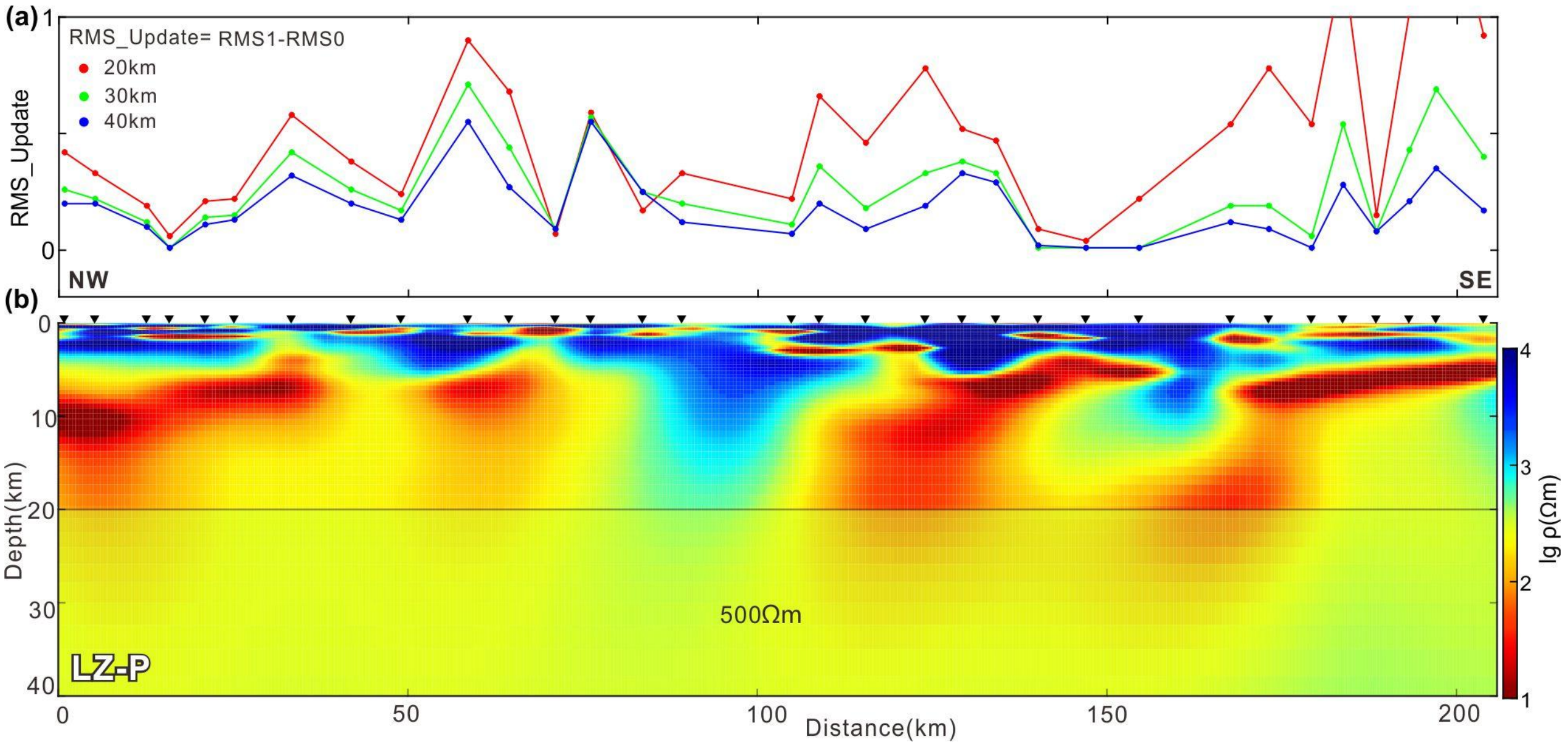

Figure S2-1. Changes in RMS misfit after replacing the resistivity values below depths of 20 km, 30 km, and 40 km.

## S2.2 Sensitivity tests of upper-crustal anomalies

To further evaluate the reliability of the resistivity structure derived from the 3-D inversion, sensitivity tests were performed for representative upper-crustal resistivity anomalies.

**C1:** C1 is a conductive layer within the Central Guangxi-Northeastern Guangxi Depression, with a resistivity of approximately 20 Ω·m. Its resistivity was successively assigned values of 20, 200, and 2000 Ω·m, and forward modeling was performed for each modified model to obtain the RMS misfit distributions (Figure S2-2). The results show that replacing the resistivity of C1 with 200 or 2000 Ω·m produces substantial RMS misfit changes, indicating that the observed data are highly sensitive to this anomaly and confirming the reliability of C1.

**C2:** C2 is located beneath the southeastern part of profile LZ-P at depths of approximately 5-25 km, with a resistivity of about 20 Ω·m. Its resistivity was successively replaced by 20, 200, and 2000 Ω·m, followed by forward modeling to obtain the corresponding RMS misfit distributions (Figure S2-3). The results show substantial RMS changes when the resistivity of C2 is replaced by 200 or 2000 Ω·m, supporting the reliability of this conductive anomaly.

**C3:** C3 is located beneath the southeastern end of profile LZ-P, primarily at depths of 4-25 km. It exhibits a nearly horizontal, layered geometry, with a resistivity of approximately 20 Ω·m. Its resistivity was successively replaced by 20, 200, and 2000 Ω·m, followed by forward modeling to obtain the RMS misfit distributions of the modified models (Figure S2-4). If substantial changes in RMS misfits occur when the resistivity is replaced by 200 and 2000 Ω·m, this indicates that the conductive anomaly is well constrained by the observed data.

**R1:** The resistive anomaly R1 is located northwest of the Liuzhou earthquake swarm at depths of approximately 2-5 km, where the resistivity is about 10000 Ω·m. The resistivity of R1 was successively assigned values of 100, 1000, and 10000 Ω·m, and forward modeling was performed for each case (Figure S2-5). The results show pronounced RMS changes when R1 is replaced by 100 or 1000 Ω·m, whereas only minor changes occur when it is assigned a resistivity of 10000 Ω·m. These results confirm the reliability of the resistive anomaly R1.

**R2:** The resistive anomaly R2 is located southeast of the Liuzhou earthquake swarm at depths of approximately 2-15 km. Its resistivity was successively assigned values of 10, 100, and 1000 Ω·m, and corresponding forward calculations were performed to obtain the RMS misfit distributions (Figure S2-6). The RMS misfit changes only slightly when the resistivity is set to 1000 Ω·m, supporting the reliability of this resistive anomaly.

**R3:** The resistive anomaly R3 overlies C2 in the central-southeastern part of profile LZ-P at depths of 0-4 km. Its resistivity was replaced by 100, 1000, and 10000 Ω·m, followed by forward modeling (Figure S2-7). Substantial RMS changes at 100 and 1000 Ω·m, but minor changes at 10000 $\Omega \cdot m$, would indicate that R3 is well constrained by the observed data.

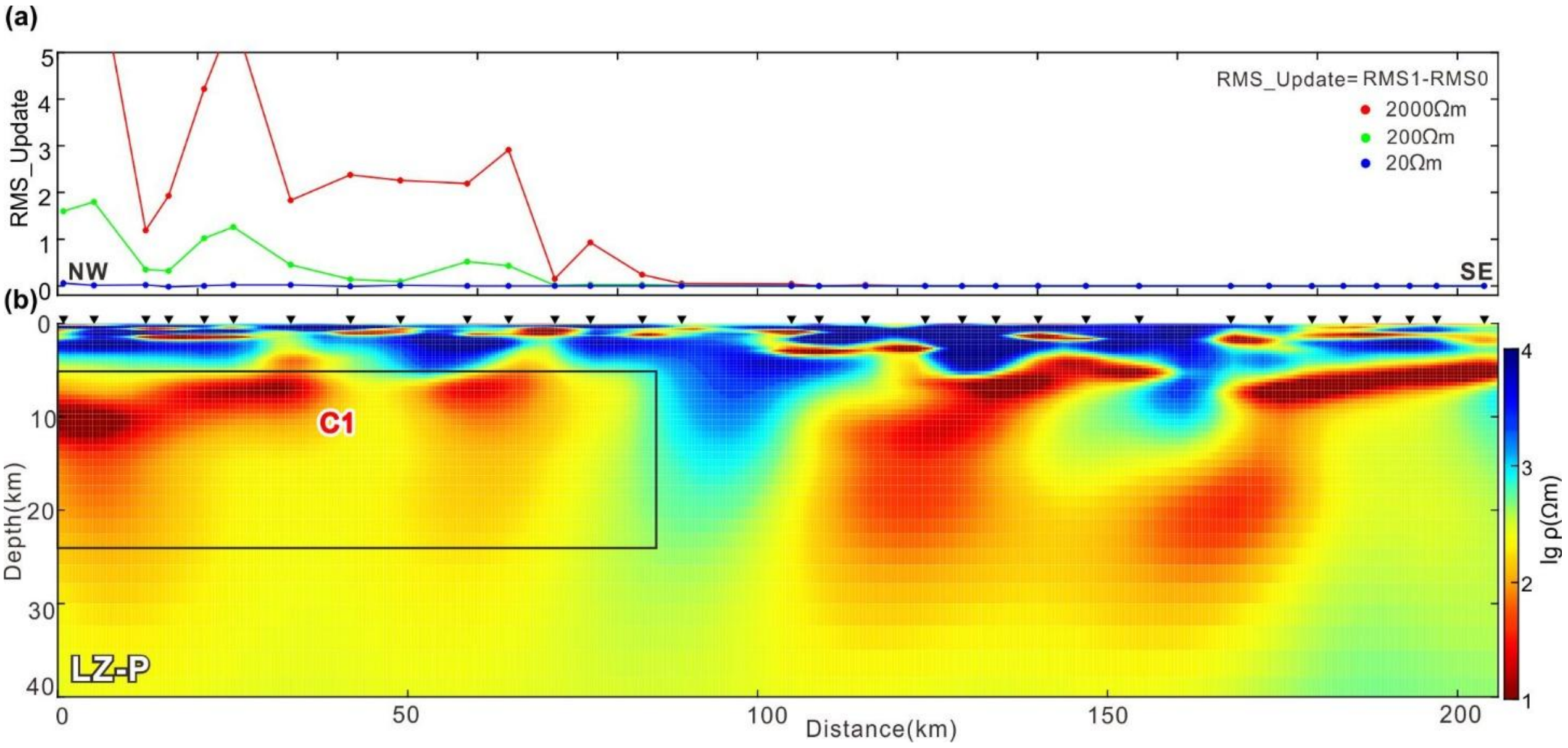

Figure S2-2. Changes in RMS misfit after modifying the resistivity of anomaly C1.

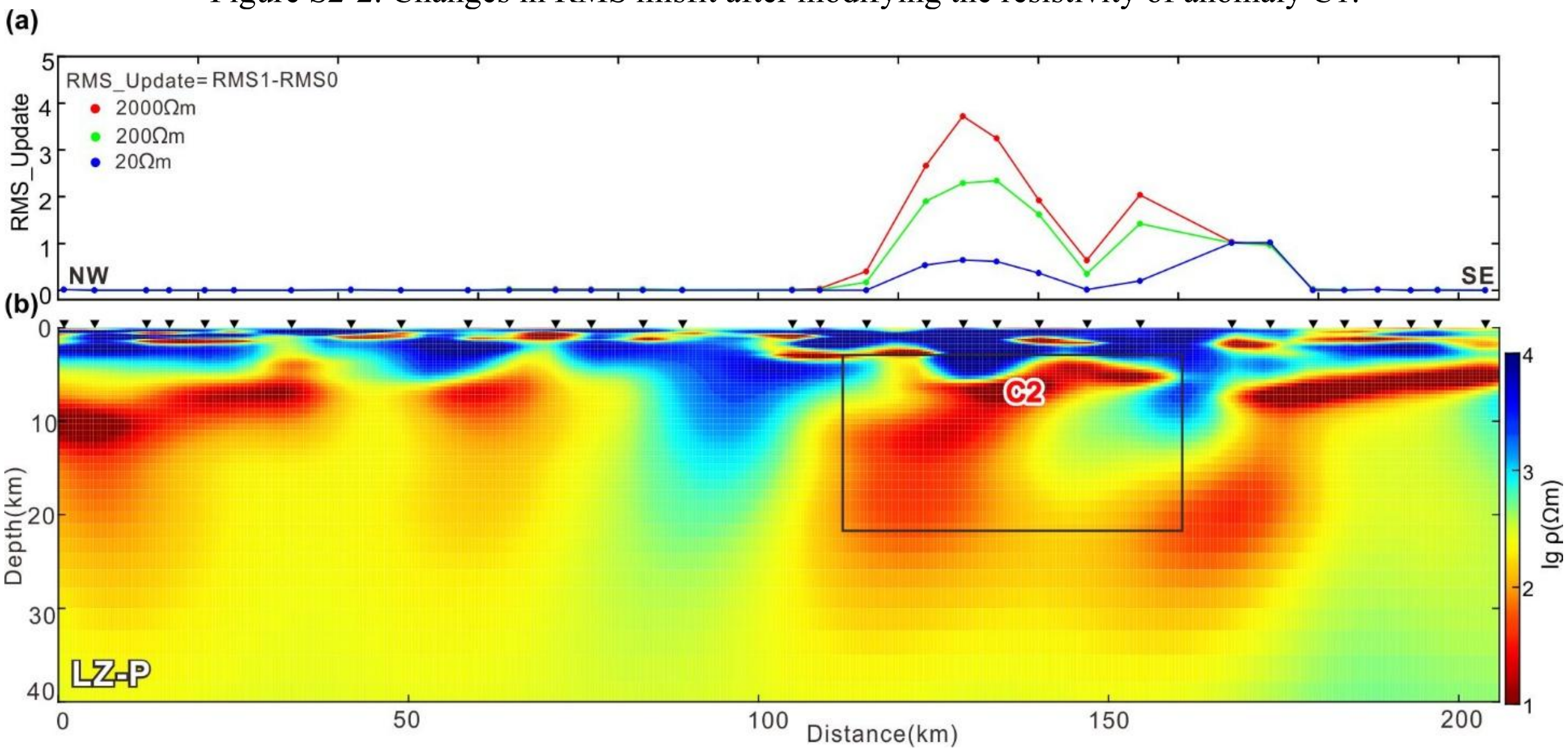

Figure S2-3. Changes in RMS misfit after modifying the resistivity of anomaly C2.

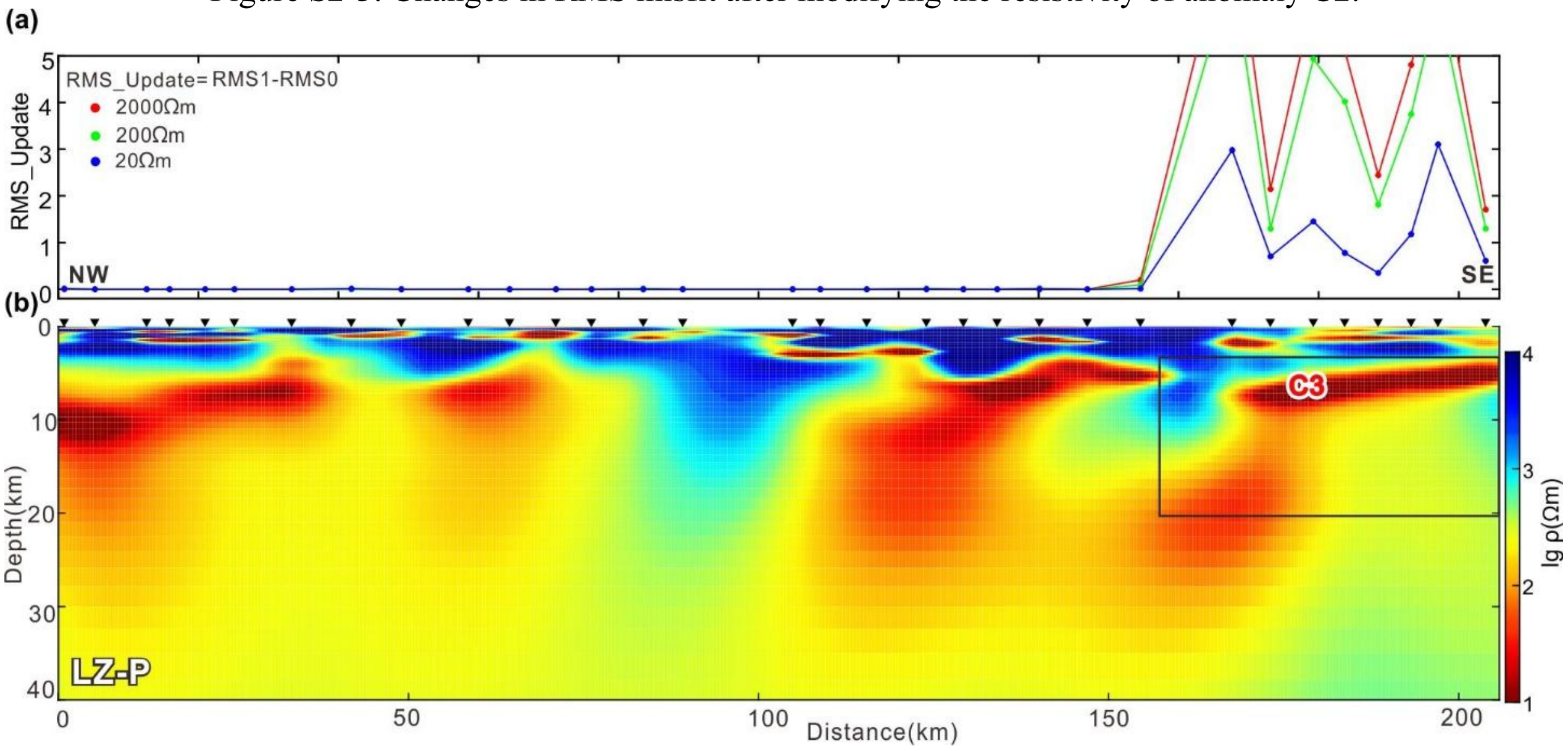

Figure S2-4. Changes in RMS misfit after modifying the resistivity of anomaly C3.

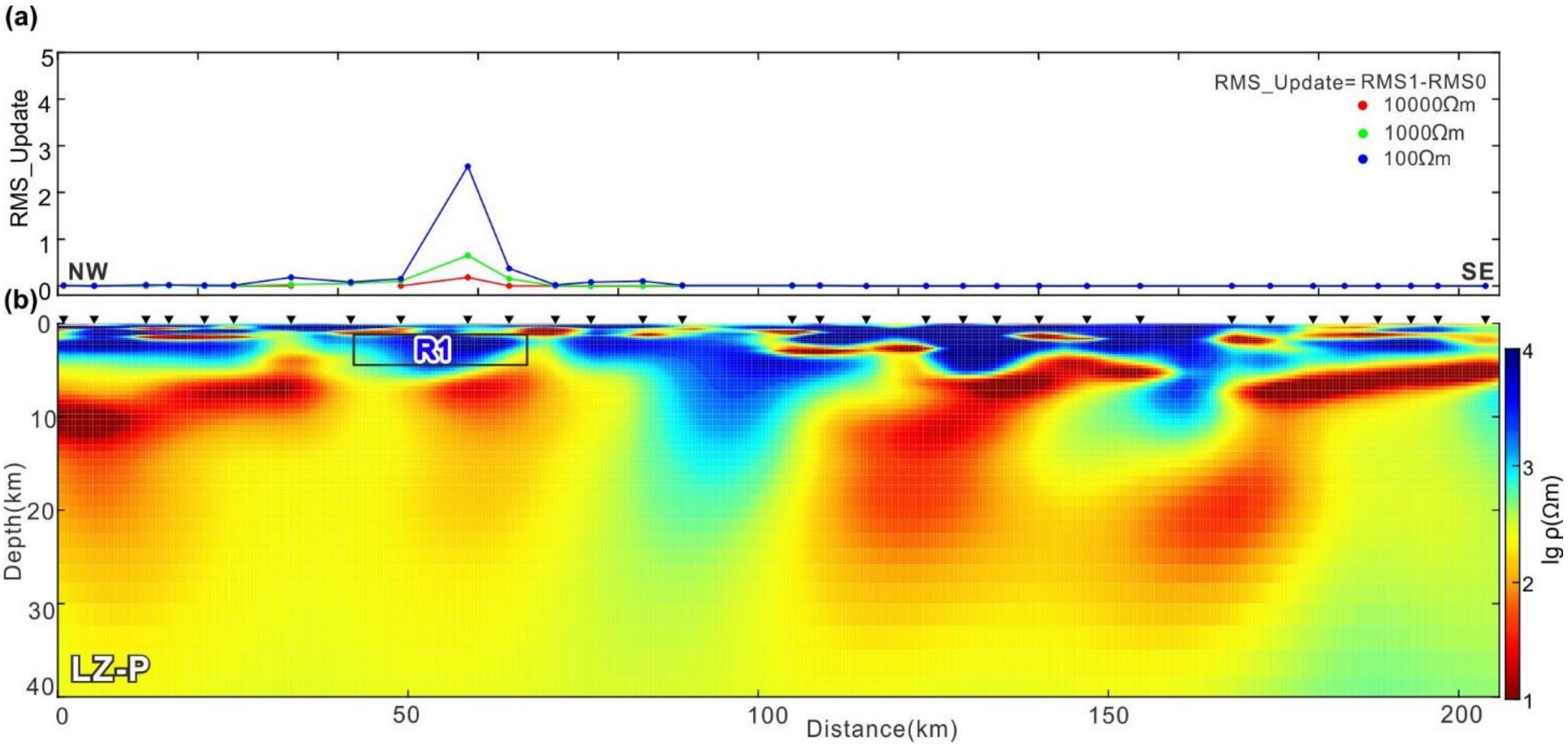

Figure S2-5. Changes in RMS misfit after modifying the resistivity of anomaly R1.

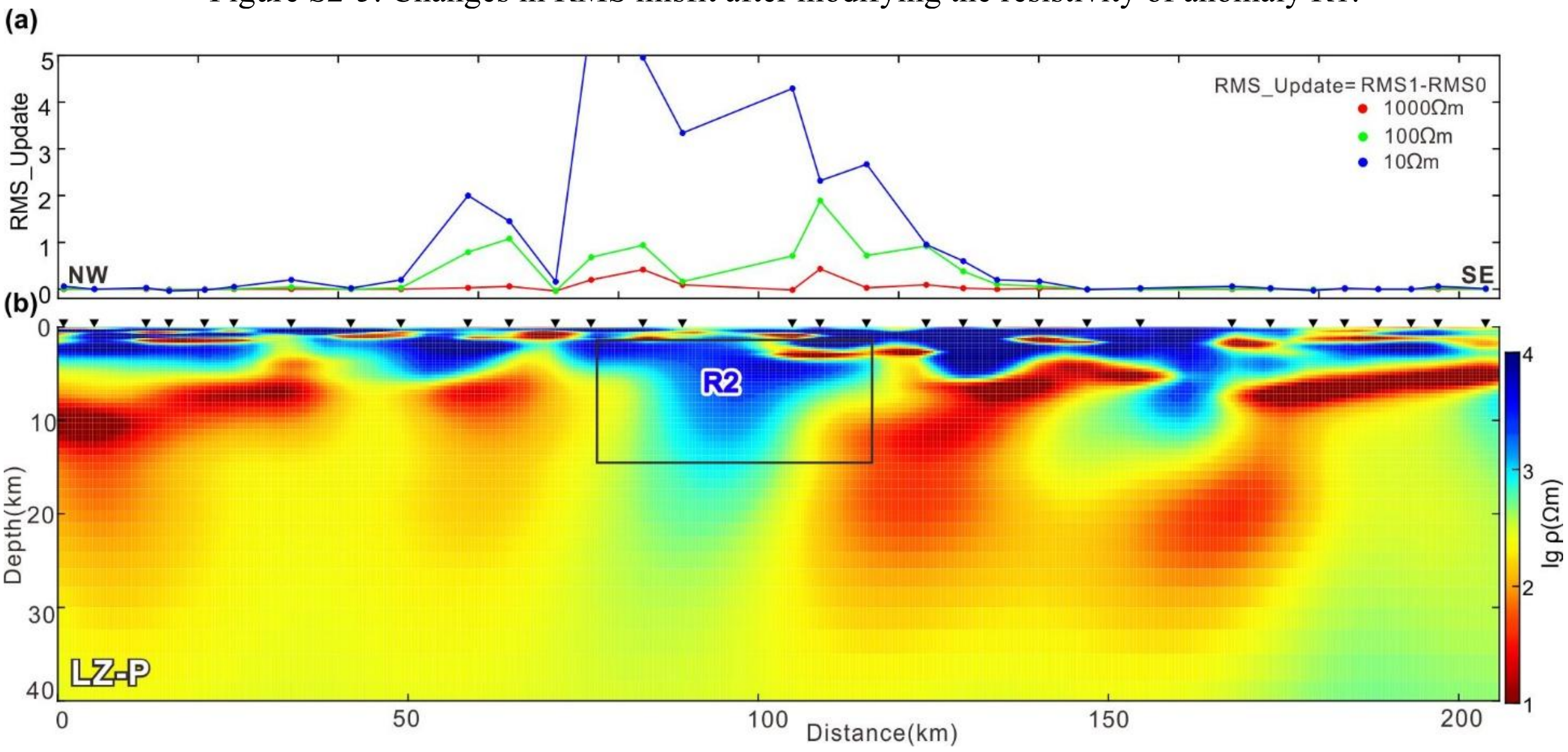

Figure S2-6. Changes in RMS misfit after modifying the resistivity of anomaly R2.

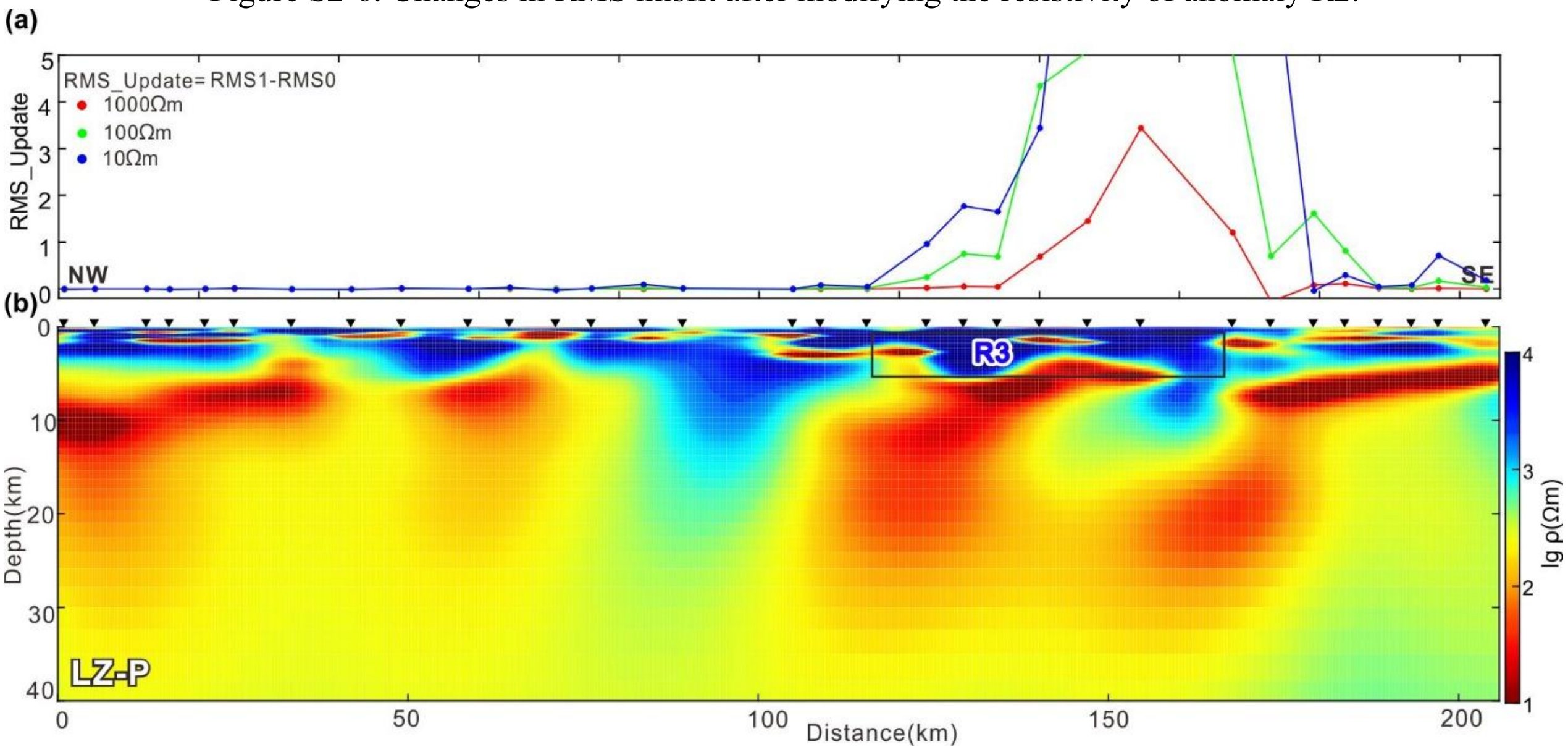

Figure S2-7. Changes in RMS misfit after modifying the resistivity of anomaly R3.

## S2.3 Sensitivity test of the off-profile resistivity structure in the earthquake source region

Figure S2-8 shows the spatial distribution of the MT stations, earthquake epicenters, major faults, and horizontal inversion mesh, as well as the correspondence between the model coordinate system and geographic directions. The five cells in the X direction refer only to the core mesh rather than the entire 3-D inversion domain. Ten padding cells were added on each side of the core region, with their widths increasing geometrically by a factor of 1.5. Although the earthquake epicenters are located approximately 15 km northeast of the MT profile, near the transition between the core mesh and the padding cells, they remain within the entire inversion domain. However, given the relatively limited lateral coverage of the MT stations, a resistivity perturbation sensitivity test was conducted to further assess the reliability of the resistivity structure in the earthquake source region and the ability of the observed data to constrain off-profile anomalies.

Based on the preferred 3-D inversion model, a local volume encompassing the mainshocks and aftershock distribution was selected as the test body (the box in Figure S2-9a). While keeping the remainder of the model unchanged, the resistivity within this volume was uniformly assigned values of 20, 200, and 2000 $\Omega \cdot m$, respectively, and forward responses were calculated for each modified model. The sensitivity of the MT observations to the electrical structure of the source region was then evaluated by comparing the data misfits of the modified models with those of the preferred model.

The results show that when the resistivity of the source region is changed to 2000 $\Omega \cdot m$, the RMS misfits at several sites near the projected position of the source region increase markedly, with the most pronounced changes concentrated around the source region. When the resistivity is set to 200 $\Omega \cdot m$, the RMS misfit also increases, although to a substantially lesser extent. In contrast, only minor overall RMS changes are observed when the resistivity is set to 20 $\Omega \cdot m$ (Figure S2-9b). These results indicate that, although the source region is located approximately 15 km laterally from the MT profile, the observed data remain sensitive to relatively large-scale resistivity variations in this region and, in particular, can effectively rule out a highly resistive structure beneath the source region. Therefore, the relatively low-to-moderate resistivity characteristics imaged in the source region are constrained to some extent by the observations and cannot be attributed solely to smooth lateral extrapolation of the off-profile model during the 3-D inversion. Nevertheless, the data provide relatively limited resolution of the absolute resistivity magnitude of the conductive anomaly.

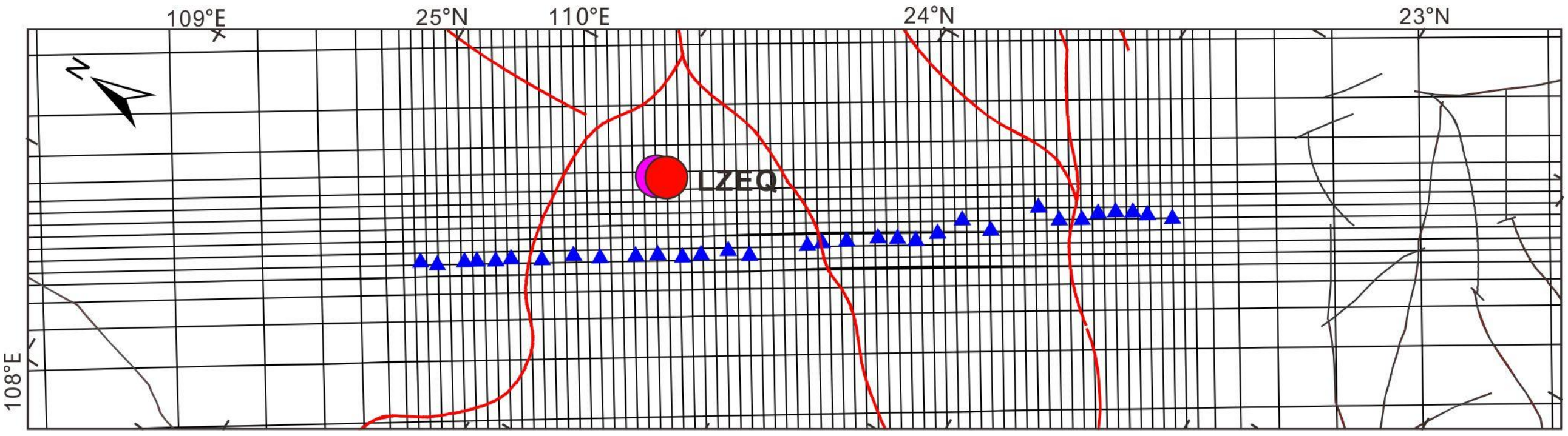

Figure S2-8. Horizontal mesh configuration of the 3-D inversion model and spatial distribution of MT stations, earthquake epicenters, and major faults.

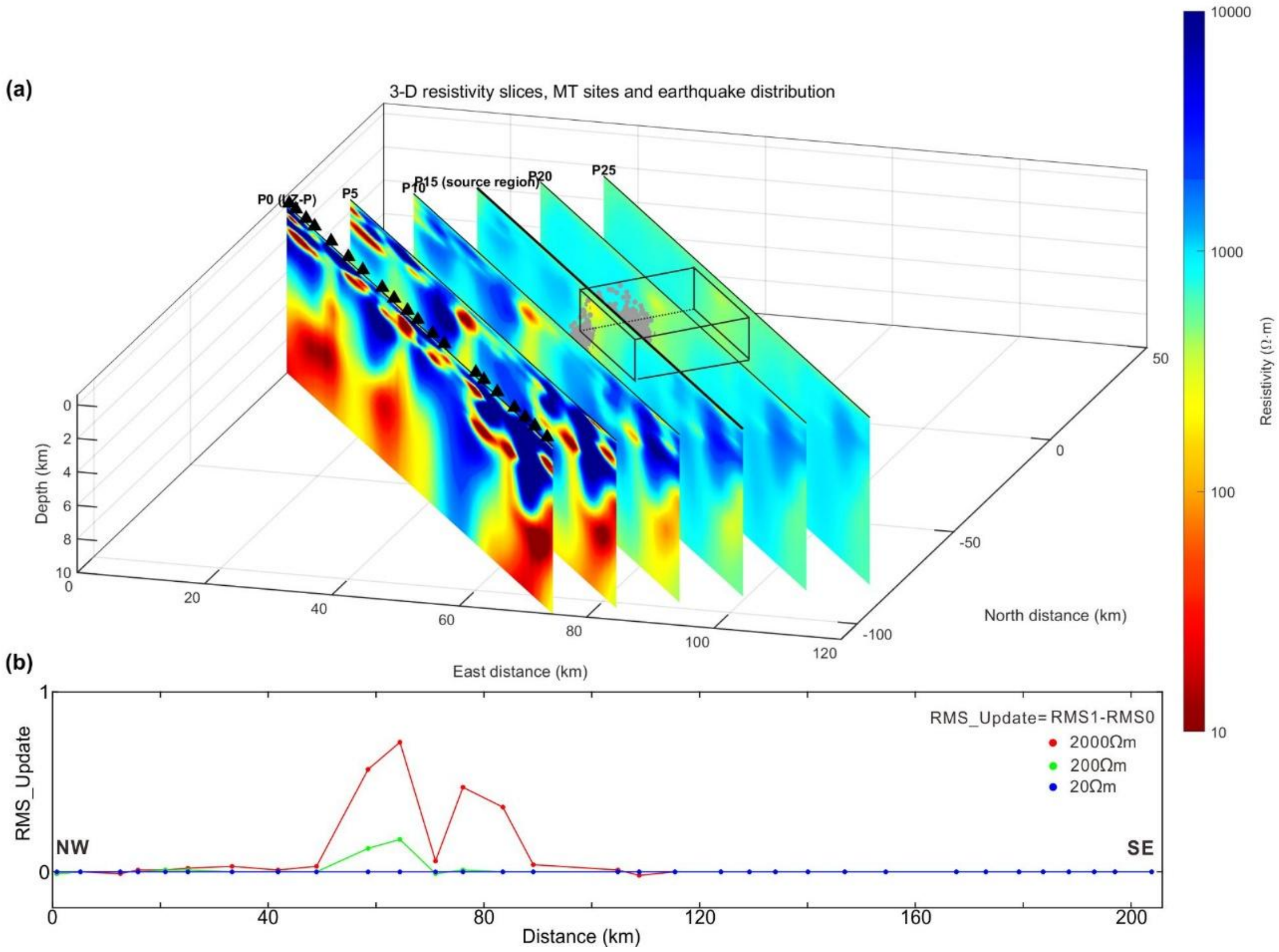

Figure S2-9. 3-D resistivity structure and sensitivity test of the electrical anomaly in the source region. (a) 3-D resistivity slices, MT sites, and earthquake distribution; (b) changes in RMS misfit for different assigned resistivity values.

# Supplementary Material 3： The Liuzhou earthquake catalog and temporal ETAS analysis

## S3.1 Catalog quality and frequency – magnitude distribution

The swarm catalog extends from 07:46:53 on 17 May to 23:52:11 on 25 May 2026 (Beijing time). Removal of one duplicate left 1,464 earthquakes of magnitude 0.0–5.7. The China Earthquake Networks Center (CENC) reported both mainshocks as $M5.2$. We retained their original catalog magnitudes of 5.7 and 5.4, respectively, for Fig. S3-1, event selection and the productivity law.

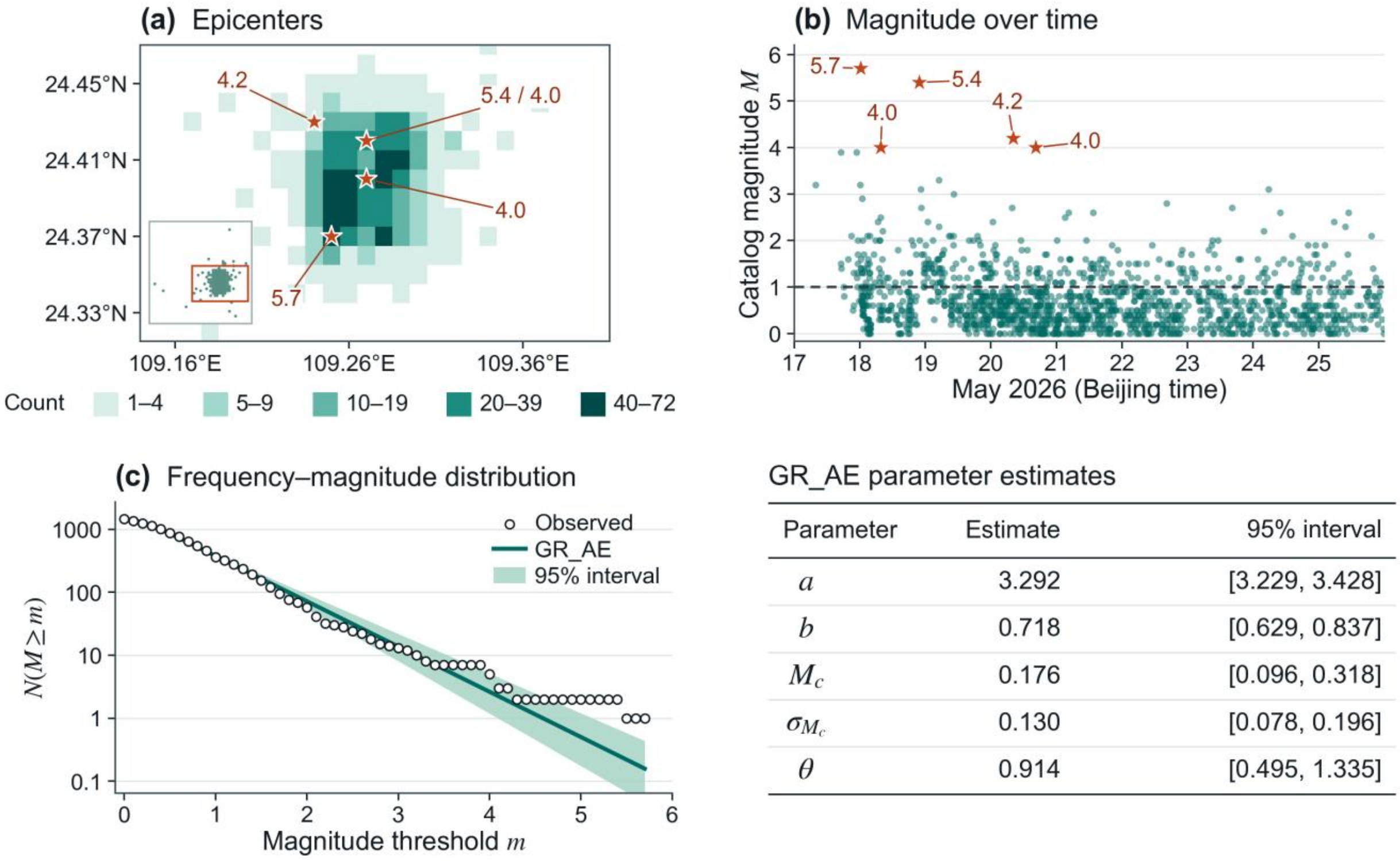

GR_AE parameter estimates

| Parameter | Estimate | 95% interval |
| --- | --- | --- |
| $a$ | 3.292 | [3.229, 3.428] |
| $b$ | 0.718 | [0.629, 0.837] |
| $M_c$ | 0.176 | [0.096, 0.318] |
| $\sigma_{M_c}$ | 0.130 | [0.078, 0.196] |
| $\theta$ | 0.914 | [0.495, 1.335] |

Figure S3-1. (a) Epicentral counts on a 0.01° grid. The inset shows the full extent and the area enlarged. (b) Magnitudes through time. The dashed line marks the selection threshold. Stars indicate the five events of $M \geq 4.0$, two of which share one location. (c) Cumulative counts, the GR_AE fit, its pointwise 95% bootstrap band and parameter estimates with 95% percentile intervals.

Coordinates are reported to 0.01°. Of 135 distinct epicentral positions, several are shared by many events. A total of 1,365 events (93.2%) fell within 5 km of the median epicenter (109.27°E, 24.40°N). We used relocated hypocenters for the migration analysis. The daily count peaked on 20 May (277 events, including 231 below magnitude 1.0), whereas the count for $M \geq 1.0$ peaked on 19 May (74 events). The proportion below 1.0 increased from 62.7% on 18–19 May to 81.0% on 20–25 May. Changes in detectability could contribute to this difference.

Following Wang et al. (2025) and Li et al. (2026), we fitted GR_AE at 0.1-unit intervals, weighting log-count residuals by the square root of the cumulative count. We drew 200 bootstrap samples of individual events.

$$\log_{10} N(M \geq m) = a - bM_c - b\sigma_{M_c} A_\theta(x),\ x = (m - M_c)/\sigma_{M_c}. \tag{A1}$$

For $x \leq 0$, $A_\theta(x) = e^x/(1+\theta)$, and for $x > 0$, $A_\theta(x) = x + e^{-\theta x}/(1+\theta)$. The high-magnitude asymptote has intercept $a$ and slope $-b$. $M_c$, $\sigma_{M_c}$ and $\theta$ describe the location, width and asymmetry of the transition. The threshold of 1.0 exceeds the pooled estimate $M_c = 0.176$ to reduce sensitivity to transient incompleteness.

## S3.2 Temporal ETAS models and cumulative estimation

### S3.2.1 Target earthquakes and conditioning history

We selected all 361 swarm events with $M \geq 1.0$, including 41 at the threshold. Of 54 CENC events recorded during 1979–2025 within 20 km of the midpoint of the two reported mainshock epicenters (109.260°E, 24.375°N), 52 met this threshold. They enter only as potential parents. The radius applies only to the historical search. The CENC archive used here ends on 4 February 2026 and provides no continuous microseismic baseline before the first rainfall episode.

Time is measured in days from 00:00 on 17 May, assuming continuous coverage until the first record. The first window includes all 160 target events on 17–19 May. We extended the end by one full day at a time through 25 May, refitting each model over seven intervals $[0, T)$ with $T = 3, \ldots, 9$ days. We retained the one pair of targets with identical times to the nearest second and disallowed mutual triggering.

### S3.2.2 Conditional intensity and likelihood

Conditional on the history $\mathcal{H}_t$, the rate is the sum of the background and the contributions of all earlier earthquakes (Ogata, 1988). Both models use only magnitude-dependent productivity and a temporal kernel.

$$\lambda(t|\mathcal{H}_t) = \mu(t) + \sum_{i:t_i<t} g_i(t - t_i),\ g_i(u) = K_1 e^{\alpha(M_i - M_0)} h(u). \tag{A2}$$

$$h(u) = \frac{(u+c)^{-p}}{\int_0^1 (v+c)^{-p}\,dv},\ u > 0,\quad \mu_{\mathrm{C}}(t) = \mu,\ \mu_{\mathrm{T}}(t) = \mu_0 e^{\beta t}. \tag{A3}$$

For $M_0 = 1.0$, $K_1$ is the expected number of direct offspring of a threshold event in its first day. The kernel continues beyond one day. The parameters $\alpha$, $c$ and $p$ govern productivity, time offset and decay, respectively. The slope $\beta$ may have either sign. Setting $\beta = 0$ recovers the constant model. Only targets enter the log sum, whereas the integral includes the contributions of historical parents.

$$l = \sum_{k:0 \leq t_k < T} \log \lambda(t_k) - \int_0^T \lambda(t)\,dt. \tag{A4}$$

### S3.2.3 Expectation–maximization algorithm

In the E-step we assigned posterior probabilities to the background and each potential parent (Veen and Schoenberg, 2008).

$$z_k = \frac{\mu(t_k)}{\lambda(t_k)},\quad w_{ki} = \frac{g_i(t_k - t_i)}{\lambda(t_k)},\quad z_k + \sum_{i:t_i<t_k} w_{ki} = 1. \tag{A5}$$

In the M-step we maximized the expected complete-data log likelihood for the two components separately. The constant rate is $\sum_k z_k/T$. We updated the initial rate at a given $\beta$ using Eq. (A6) and optimized $\beta$ and the triggering parameters. Each parent contributed only over lags within the observation window.

$$\widehat{\mu}_0(\beta) = \frac{\sum_k z_k}{\int_0^T e^{\beta t}\, dt}, \quad f_{\text{trig}} = \frac{1}{N} \sum_{k=1}^{N} (1 - z_k). \tag{A6}$$

## S3.3 Cumulative parameter estimates and triggered fractions

We used three starting points for the constant model and four for the time-varying model, retaining the converged solution with the highest likelihood. Independent direct maximization reproduced all 14 log likelihoods to within $10^{-6}$. In both models, estimates of first-day productivity generally decreased and the productivity exponent increased as the sample grew (Fig. 10a, b). The successive estimates share observations.

Table A1. Temporal ETAS estimates for 17–25 May 2026.

| Background | $K_1$ | $\alpha$ | $c$ (d) | $p$ | $\beta$ ($d^{-1}$) | $f_{\text{trig}}$ | $\ell$ | AICc |
| --- | --- | --- | --- | --- | --- | --- | --- | --- |
| Constant | 0.243 | 1.012 | 0.0216 | 0.989 | 0 | 92.71% | 1036.792 | −2063.41 |
| Time-varying | 0.243 | 1.012 | 0.0192 | 0.958 | −0.096 | 94.61% | 1036.863 | −2061.49 |

The constant background rate was 2.925 events/day. The time-varying model gave 3.23 events/day at the start of 17 May and 1.36 at the end of 25 May. Both values lie on the same fitted curve. The estimated slope was positive for windows ending on 19–22 May, then negative, positive and negative on the last three fits (Fig. 10e).

Summing the posterior triggering probabilities for 361 targets gave 334.7 and 341.5 expected triggered events. The direct contribution from historical parents was below 0.05 event in either fit. The estimated triggered fraction describes attribution within the observed time window. Both full-window estimates of $p$ are below 1, so the fitted kernels have divergent integrals over an infinite horizon. Given finite-sample, boundary and censoring effects (Li et al., 2025), we do not infer an infinite-horizon branching ratio or criticality from these fractions.

## S3.4 Model evaluation and triggering within the doublet

### S3.4.1 In-sample fit and one-day-ahead evaluation

For $N$ targets and $k$ free parameters (five for the constant model and six for the time-varying model), we computed the small-sample corrected Akaike information criterion. Differences are reported as time-varying minus constant.

$$\mathrm{AICc} = -2l + 2k + \frac{2k(k+1)}{N-k-1}. \tag{A7}$$

Allowing the background rate to vary increased the log likelihood by only 0.071 and raised AICc by 1.93 (Table A1). For each test day from 20 to 25 May we fixed parameters at their preceding-day estimates and updated the triggering history as events occurred. The conditional log score for day $B$ is given by Eq. (A8). Higher values indicate better performance.

$$S(B) = \sum_{k:t_k \in B} \log \lambda(t_k) - \int_B \lambda(t)\,dt. \tag{A8}$$

Table A2. Conditional log scores for the six test days.

| Test day | Events | Constant | Time-varying | Difference |
| --- | ---: | ---: | ---: | ---: |
| 20 May | 46 | 128.38 | 117.35 | −11.03 |
| 21 May | 48 | 135.91 | 136.25 | +0.34 |
| 22 May | 28 | 64.26 | 61.69 | −2.57 |
| 23 May | 24 | 51.47 | 51.27 | −0.20 |
| 24 May | 36 | 91.16 | 91.00 | −0.16 |
| 25 May | 19 | 35.00 | 34.37 | −0.64 |
| **Total** | **201** | **506.18** | **491.93** | **−14.25** |

The constant model scored higher on five days. Of its total advantage of 14.25, 11.03 (77%) accrued on 20 May, when extrapolation of the initial three-day estimate of $\beta$ (+0.875 $d^{-1}$) overpredicted the rate. The comparison is confined to the later part of this sequence.

### S3.4.2 Parameter uncertainty and the observation start

Profiling each quantity over the other parameters with $2(l_{\max} - l) \leq 3.841$ gave a range of −7.01 to +0.27 $d^{-1}$ for $\beta$, including zero. Corresponding triggered fractions ranged from 78.07% to 99.11% and from 77.43% to 99.72%. These support ranges have no simulation-based coverage calibration. Conditioning on the first event and scoring only the next 360 gave fractions of 93.51% and 94.94% and $\beta = -0.117$ $d^{-1}$.

### S3.4.3 Conditional intensity at the second mainshock

The two full-window fits assigned 25.2% and 25.7% of the intensity at the second mainshock to the first, and 51.9% and 51.8% to the 56 intervening events. Summing products of parent probabilities along all paths from the first mainshock to the second gave total descendant weights of 59.5% and 60.1%. Its background probability in the time-varying model changed from 39.0% in the fit ending on 19 May to 8.2% on 25 May. These window-dependent weights describe timing and cannot identify a physical stress-transfer path.

# References：